\documentclass[9pt,letterpaper,twocolumn]{extarticle}
\usepackage[letterpaper,hmargin=54pt,vmargin=0.85in,columnsep=24pt]{geometry}
\usepackage[T1]{fontenc}
\usepackage{amsmath,amsthm,amssymb}
\usepackage{xurl}
\usepackage[numbers,sort&compress]{natbib}
\theoremstyle{definition}
\newtheorem{definition}{Definition}
\theoremstyle{plain}
\newenvironment{ethics}{\section*{Ethical Considerations}}{}
\newenvironment{openscience}{\section*{Open Science}}{}
\newenvironment{ai}{\section*{AI Use}}{}
\newcommand{\keywords}[1]{\par\noindent\textbf{Keywords:} #1\par}

\author{%
  \textbf{Gauri Pradhan}\textsuperscript{1}\thanks{This work was done during Gauri Pradhan’s internship at Nokia Bell Labs.}\quad
  \textbf{Antti Koskela}\textsuperscript{2}\quad
  \textbf{Tejas Kulkarni}\textsuperscript{2}\\[0.4em]
  {\small\textsuperscript{1}University of Helsinki, Helsinki, Finland}\\
  {\small\textsuperscript{2}Nokia Bell Labs, Espoo, Finland}%
}

\date{}
\usepackage{xcolor}
\usepackage[colorlinks=true,allcolors=black,linkcolor=blue,citecolor=blue, urlcolor=blue]{hyperref}
\usepackage{enumitem}
\usepackage{graphicx}
\usepackage{tabularx}
\usepackage{booktabs}
\usepackage{array}
\usepackage{multirow}
\usepackage{algorithm}
\usepackage{algpseudocode}
\usepackage{placeins}
\usepackage{xpatch}
\xpatchcmd{\algorithmic}{\labelwidth 1.2em}{\labelwidth 1.8em}{}{%
  \PackageError{fedprivpetal}{Could not widen algorithmic line numbers}{}}
\newcommand{\database}{\mathcal{D}}

\newcommand{\parent}{\mathcal{P}}

\newcommand{\child}{\mathcal{C}}

\newcommand{\attributes}{\mathcal{A}}

\newtheorem{privacylemma}{Lemma}
\newtheorem{privacytheorem}{Theorem}
\begin{document}

\title{\Huge Federated Multi-Relational Data Synthesis with Differential Privacy 
}

\maketitle
\begin{abstract}
  % Abstract goes here in the dedicated environment.
Traditional differentially private data synthesis algorithms predominantly assume centralized access to the protected data. This assumption overlooks the practical setting in which data is horizontally partitioned across multiple clients. If clients synthesize their data independently, combining their synthetic datasets may yield a biased estimate of the global data distribution. Existing private data synthesis algorithms for the federated setting focus on single-relation databases. In practice, databases usually contain multiple relations, and analyses of these databases depend on the relationships between records across relations. In this paper, we adapt PrivPetal, a state-of-the-art algorithm for differentially private relational data synthesis, to the federated setting. We propose two variants, both of which keep source records at the clients. In the \textit{trusted-server} setting, the server receives exact client summaries and adds noise to their sum. In the \textit{honest-but-curious} server setting, the server follows the protocol but may use the messages it receives to infer information about individual groups. Each client therefore adds noise before transmission to protect each parent and its dependent records.
We evaluate both variants on California census, Instacart, and AirBnB database, using centralized PrivPetal as a baseline for within-relation fidelity and the accuracy of aggregate queries across linked relations. On California census, both variants achieve a median relative query error of at most $2\times$ that of centralized PrivPetal across all privacy budgets.
\end{abstract}


\section{Introduction}

Differential privacy (DP) \cite{DBLP:journals/fttcs/DworkR14} was initially proposed to enable the use of sensitive information in data analysis. It limits how much the output distribution can change when a protected entity is added or removed. Differentially private tabular data synthesis has become a means of sharing sensitive data for downstream tasks. This enhances the reusability of the data: analysts can issue further queries on the synthetic release without incurring additional privacy loss. The practical utility of synthetic datasets generated by such a process depends on which relationships within the reference data distribution survive the noise injected under DP. For example, regional census offices could jointly release a synthetic database with linked tables for households and individuals so that researchers can compare household composition across regions while each office retains its own protected census records.
The desired outcome of private data synthesis is a reusable database that reflects the reference population while balancing the trade-off between preserving privacy and preserving the relationships that make the data analytically useful. 

\looseness=-1 Earlier works targeting private tabular data synthesis focused on single relation databases \cite{AIM, GEM,PrivBayes,PrivSyn,PrivMRF}. 
These works were unsuited to accurately capture relationships within multi-relational databases. Applying such methods independently to each census table fails to capture cross-table dependencies, such as the association between household composition and home ownership. For example, assigning synthetic individuals to households at random would preserve both the distribution of ages recorded in the individuals table and the proportion of households that own their homes. Yet this assignment could fail to capture both the frequency with which children and older adults live together and the proportion of such households that own their homes \citep{PrivPetal}. 

Recent works, such as PrivPetal \cite{PrivPetal} and PrivLava \cite{PrivLava}, aim to address this limitation by explicitly modelling cross-table dependencies and correlations among records sharing a foreign key, enabling differentially private synthesis that preserves relational structure. However, these methods assume centralized access to the private database discounting the case wherein the private data might be distributed across clients. In cases where the clients are restricted from pooling their records, the relevant statistics required for synthetic data generation ought to be obtained through a privacy-preserving mechanism. Extending these methods to the federated setting therefore requires rethinking how relational dependencies ought to be measured, selected, and ultimately shared across clients. Existing methods for private federated data synthesis \citep{heterofedsyn,zhang2025feddpsyn} address this measurement problem for attributes within a single relation, leaving open how clients can jointly measure dependencies among records linked by foreign keys.

We address this problem by adapting PrivPetal to a cross-silo federated setting in which each parent record and all its associated child records reside at one client. Each client can therefore measure relationships within its own groups. If clients run PrivPetal separately, each client decides which relationships to preserve using only its own data. The resulting tables reflect the patterns learned at each client and, even when combined, may miss relationships present in the population as a whole. The challenge is to decide which statistics clients should share and how to combine them so the server can learn relationships across the whole population. Our adaptation aggregates client measurements during synthesis. Each client counts how often selected combinations of parent and child attributes occur in its records, giving each eligible parent group the same total weight. These weighted counts, which PrivPetal \cite{PrivPetal} calls normalized permutation marginals (NPMs), can be added across clients to obtain the same counts as if the records were pooled. This allows the server to select relationships using aggregate statistics while the records local to the clients remain protected. The server uses noisy estimates of these aggregate counts to select relationships while each client retains its records locally. We calibrate the noise to how much the counts can change when one parent record and all its associated child records are added or removed. Thus, our method aims to ensure root-level privacy.
% We address this problem by adapting the PrivPetal algorithm \citep{PrivPetal} for a \textit{cross-silo federated setting}, where the participating clients collaborate by sharing their statistical summaries with the server while retaining their private relational databases locally. We focus on a setting wherein each parent record and its associated child records are held by a single client. Thus, our method aims to ensure root-level privacy.

\textbf{Our Contributions} can be summarized as follows:

\begin{itemize}[leftmargin=2em,nosep]
    \item We adapt PrivPetal \citep{PrivPetal} to synthesize linked relations from horizontally partitioned relational databases under two different trust models. In the trusted-server variant, the server adds noise after aggregating per-client statistical summaries. In the honest-but-curious server variant, each client perturbs its summaries before transmission. 
    
    In both variants, the server must use the available privacy budget to decide which relationships to prioritize when synthesizing a given attribute. For example, when synthesizing household members in the aforementioned census database, it must decide whether to model a resident's age jointly with the ages of others in the household. For each candidate pair of attributes, the server compares their estimated joint counts with the counts expected if the attributes were independent within groups of the same size. The resulting dependency score guides the selection of attributes to model together. Computing the score from perturbed counts introduces bias because the score is a nonlinear function of those counts. We also introduce a bias correction for estimating attribute dependencies using noisy statistics (Section~\ref{sec:proposed_algorithm}).
    % \item We adapt PrivPetal \citep{PrivPetal} to synthesize linked relations from horizontally partitioned relational databases under two server trust models. In the trusted-server variant, the server adds noise after aggregating per-client statistical summaries. In the honest-but-curious server variant, each client perturbs its summaries before transmission (Section~\ref{sec:proposed_algorithm}). 

    \item We establish an end-to-end $(\varepsilon,\delta)$-DP guarantee for the addition or removal of a parent and its dependent child records. The analysis accounts for adaptive marginal selection and covers the synthetic tables together with the noisy measurements released under each trust model (Section~\ref{sec:privacy_analysis}).
    
    \item We evaluate our proposed federated methods against centralized PrivPetal on diverse datasets such as California \citep{California}, Instacart \citep{Instacart}, and AirBnB \citep{Airbnb}. We assess within-table fidelity and aggregate queries over linked records. We also examine the effects of client count and heterogeneity and evaluate classifiers trained on synthetically generated datasets against held-out real dataset (Section~\ref{sec:results}).
\end{itemize}

\section{Related Work}

Private tabular data synthesis methods, such as PrivSyn \cite{PrivSyn} and PrivMRF \cite{PrivMRF}, generate synthetic data from noisy distributions over selected attribute subsets but extending it to multi-relational database would be non-trivial since this approach loses dependencies between parents and children (inter-table correlations) and among children sharing a parent (intra-group correlations). Even flattening the database into a joined table would not resolve the problem since, (a) removing join keys would cause us to lose group membership information, (b) high dimensionality of the flattened relation would cause the computational cost of the synthesis to grow exponentially. 
PrivLava \cite{PrivLava} and PrivPetal \cite{PrivPetal} can address these concerns as they explicitly model the relational dependencies. PrivLava learns latent group types but repeated private measurements during iterative learning can rapidly consume privacy budget. PrivPetal helps alleviate this issue as it represents parent-child relationships through permutations relations, avoiding direct synthesis of join-key values. However, these methods assume centralized access to private databases. They cannot be directly extended to federated setting with trivial adjustments.
Federated approaches, such as HeteroFedSyn \cite{heterofedsyn} and FedDPSyn \cite{zhang2025feddpsyn}, allow for distributed measurement selection for heterogenous tabular data (clients may vary in terms of the data distribution) through compact projections and noise-aware, adaptive selection. They are, however, limited to single-relation databases. Extending it requires measurement of relational dependencies and privacy bounds for parent-child groups, rather than individual rows.

Marginal-based methods such as PrivLava \citep{PrivLava} and PrivPetal \citep{PrivPetal} use noisy low-dimensional measurements to provide differential privacy while preserving accuracy for the queries captured by those measurements. Neural network–based methods for multi-relational data synthesis generally aim to preserve data fidelity and downstream utility across relational schemas \citep{SyntheRela}. Methods such as ClavaDDPM \citep{ClavaDDPM} uses cluster labels to guide child-table generation, while GRDM \citep{GRDM} and RelDiff \citep{RelDiff} jointly denoise attributes over a foreign-key graph. These neural methods were also developed for centrally accessible data. Applying them in the federated setting would require a training protocol that keeps raw records at the clients and provides group-level differential privacy.

% \section{Federated Setup}

% Conventional private data synthesis methods in a federated setting mainly focus on single-relation data synthesis, for example, HeteroFedSyn \citep{heterofedsyn}. On the other hand, methods suited to multi-relational synthesis, such as PrivPetal \citep{PrivPetal} and PrivLava \citep{PrivLava}, assume centralized access to the relational database. 

% We consider a \textit{cross-silo} federated setting comprising $K$ clients, where each client $k$ maintains a local relational database $\database_k = \{\relation_{k,1}, \relation_{k,2}, \cdots, \relation_{k,m} \}$, consisting of $m$ tables. The databases across clients share a common schema, including attribute domains and primary-foreign key constraints. There is a horizontal partition among clients: each client holds a disjoint set of records. Foreign-key references are co-located with the corresponding parent record with the same client. 

\section{Problem Statement}
\label{problem_statement}

Conventional private data synthesis methods in a federated setting mainly focus on single-relation data synthesis, for example, HeteroFedSyn \citep{heterofedsyn}. On the other hand, methods suited to multi-relational synthesis, such as PrivPetal \citep{PrivPetal} and PrivLava \citep{PrivLava}, assume centralized access to the relational database. 

We consider a cross-silo federated setting with $K$ clients. Each client $k$ has a local relational database $\mathcal{D}_k$. All clients use the same schema, which specifies the tables (\textit{relations}), their columns (\textit{attributes}), and the keys that link their rows (\textit{records}). A \textit{primary key} uniquely identifies a row in its table. For example, consider a census database, similar to California \citep{California}, with two tables. The first contains one record per household and uses a household ID as its primary key. The second contains one record per individual and includes the ID of the household to which that individual belongs. In the individual table, the household ID is a \textit{foreign key} because it refers to the primary key of a record in the household table. We call the referenced household record the \textit{parent} and the individual records that refer to it its \textit{children}. In our federated setting, each client holds a disjoint set of records such that foreign-key references are co-located with the corresponding parent record at the same client. Then, pooling the clients’ records by relation would yield the reference database,
% In our federated setting, we assume that each parent record and all of its child records reside at the same client. Pooling the clients’ records by relation would give the reference database
\begin{equation*}
    \database=\bigcup_{k=1}^{K}\database_k.
\end{equation*}

% Our objective is to generate a synthetic relational database $\widetilde{\mathcal{D}}$ that captures the statistical properties of $\mathcal{D}$ while protecting the privacy of the contributing records.
% Each client retains its records locally and sends statistical summaries to the server. The server uses these summaries to generate $\widetilde{\mathcal{D}}$, which should follow the shared schema and approximate both the attribute distributions within tables and the dependencies between attributes of records linked by foreign keys.

Our objective is to generate a synthetic relational database $\widetilde{\database}$ that captures the statistical properties of $\database$ while protecting the privacy of the contributing records. If clients synthesize their relations independently, each ends up selecting the relationships to preserve based only its own records. Combining the resulting tables could then misrepresent relationships present in $\database$. The challenge is to determine which statistical summaries to combine during synthesis while each client retains its records locally. The server can then use these statistics to generate $\widetilde{\mathcal{D}}$, which should follow the shared schema and approximate both the attribute distributions within tables and the dependencies between attributes of records linked by foreign keys.

We formalize the privacy requirement using \emph{differential privacy} (DP). In our setting, the protected unit is a group consisting of one
parent record and all its child records. In the example above, one group consists of a household record and its members in the individuals table. DP limits how much the inclusion or exclusion of any one group can change output of the data synthesis algorithm.

\begin{definition}[Differential Privacy]
Two databases $\mathcal{D}$ and $\mathcal{D}'$ are \emph{neighbours} if one can be obtained from the other by adding or removing one protected
group at a single client. A randomized synthesis algorithm $\mathcal{M}$ satisfies $(\varepsilon,\delta)$-differential privacy if, for every pair of neighboring databases $\mathcal{D}$ and $\mathcal{D}'$ and every set $Y$ of possible outputs,
\begin{equation*}
    \Pr[\mathcal{M}(\mathcal{D}) \in Y]
    \leq e^\varepsilon \Pr[\mathcal{M}(\mathcal{D}') \in Y] + \delta.    
\end{equation*}
\end{definition}

The parameter $\varepsilon$ is the \emph{privacy budget} and $\delta$ symbolizes a small additive slack. For a fixed $\delta$, a smaller $\varepsilon$ gives a stronger privacy guarantee. A common practice is to choose a small $\delta$ no greater than $1/N$, where $N$ is the total number of protected groups across all clients.

\section{Proposed Solution}
\label{sec:proposed_algorithm}

Our method retains PrivPetal’s \citep{PrivPetal} representation of relational dependencies through normalized permutation marginals and its use of Markov random fields \citep{mrfs} for synthetic data generation. The federated adaptation modifies two steps. First, each client computes marginals over its local parent–child groups, and the server fits the model using noisy aggregate marginals. Second, for dependency selection, we replace PrivPetal’s $L_1$ score with a squared $L_2$ score that corrects for measurement noise in the aggregate marginals.

In this section, we begin by introducing the components of our framework that enables multi-relation data synthesis in a federating setting. Following that, we describe how the federated PrivPetal algorithm which achieves this in practice.

\subsection{Normalized Permutation Marginals}
\label{sec:npms}
Introduced in PrivPetal \citep{PrivPetal} paper, normalized permutation marginals or NPMs provide a reusable representation of statistical relationships in a relational database. They form the building block of our proposed framework. NPMs capture:
\begin{itemize}[nosep,leftmargin=2em]
    \item \textbf{Inter-attribute dependencies} among attributes within the same relation,
    \item \textbf{Intra-group dependencies} among child records sharing the same parent, and
    \item \textbf{Inter-relational dependencies} between tables linked by primary key-foreign key relationship.
\end{itemize}

The permutation construction avoids assigning meaning to the order in which child records appear within a group. NPMs can therefore summarize relationships among distinct children sharing a parent without depending on their ordering. Normalization prevents the number of ordered selections from inflating a group’s contribution. 

% Let $S$ denote an attribute scope involving $k$ distinct children. A group $g$ containing $s \ge k$ children provides $P(s,k) = s!/(s-k)!$ ordered selections. Its contribution to the cell $x$ is,

Consider the household–individual database described in Section~\ref{problem_statement}. Let $H_g$ denote the tuple for household $g$ in the household relation, and let $I_1,\ldots,I_s$ denote the tuples in the individual relation whose foreign key references $H_g$. An attribute scope $S$ specifies the attributes selected from the household tuple and from each of $k$ distinct individual tuples. For example, $S$ may select the age of each of two individuals in the same household. For an ordered selection $(i_1,\ldots,i_k)$, $(H_g,I_{i_1},\ldots,I_{i_k})[S]$ denotes the attribute values specified by $S$ for household $g$ and its selected individuals, taken in the selected order.
\begin{equation}
    \begin{aligned}
    m_{S,g} (x) &= \dfrac{1}{P(s,k)} \sum_{(i_1,i_2,\cdots,i_k) \in \Pi_k(g)} \\
    &\quad \mathbf{1} [(H_g, I_{i_1},\cdots, I_{i_k})[S] = x].
    \end{aligned}
\end{equation}
$\Pi_{k}(g)$ is a set of all ordered selections of $k$ distinct children. The weighting ensures that $\sum_x m_{S,g}(x)=1$. Aggregating over the groups of size $s$ gives,
\begin{equation}
    M_{S,s}(x) = \sum_{g:|g| = s} m_{S,g}(x), \qquad \sum_x M_{S,s}(x) = n_s.
\end{equation}
Depending on the scope $S$, NPMs can capture inter-attribute, intra-group, and inter-relational dependencies.

In our federated framework, we assume that each parent and its associated children reside with the same client. Clients can thus, compute the NPMs locally and send them to the server, making their NPMs additive:
\begin{equation}
    M_{S,S} = \sum_{c=1}^{K} M_{S,s}^{(c)}
\end{equation}

In the federated (local DP) setting, each client $c$ adds an independent
Gaussian noise vector $Z_{S,s}^{(c)}$ to its local measurement
$M_{S,s}^{(c)}$ before sending it to the server. The released aggregate is
\begin{equation}
    \widetilde{M}_{S,s}
    = \sum_{c=1}^{K} \left(M_{S,s}^{(c)} + Z_{S,s}^{(c)}\right),
    \qquad
    Z_{S,s}^{(c)} \sim \mathcal{N}\!\left(0,\sigma_{S,s}^{2} I\right).
\end{equation}

Whereas, with a trusted server, in the federated (central DP) setting, we add the noise only once after the aggregation:
\begin{equation}
    \widetilde{M}_{S,S} = \sum_{c=1}^{K} M_{S,s}^{(c)} + Z_{S,s}.
\end{equation}

\subsection{Markov Random Fields}
\label{sec:mrfs}
Each noisy NPM summarizes a selected
set of attributes. Following PrivPetal, we fit a Markov random field (MRF) \citep{mrfs} to these marginals to estimate the joint distribution of the modeled attributes. This distribution assigns a probability to each combination of values those attributes can take together. For example, when generating a record in the child relation $\child$, we can use this distribution to sample a child attribute given the values already generated for selected attributes of its parent record in the parent relation $\parent$.

MRF represents dependencies using an undirected graph. A node represents a modeled attribute. A \emph{factor} assigns a score to each
combination of values on its scope, the set of attributes it covers.
Attributes in the same factor are connected in the graph. For example, a
factor on a parent attribute and group size can give different scores to
different attribute--size pairs. Let $\mathcal S$ be the selected scopes,
$x$ a complete assignment of values to the modeled attributes, and $x_S$
its values on scope $S$. If $\theta_S(x_S)$ is the score for those values,
the joint probability is
\[
 p_\theta(x)=\frac{1}{Z(\theta)}\exp\!\Big(\sum_{S\in\mathcal S}\theta_S(x_S)\Big).
\]
Here $\theta$ denotes all the factor scores. The denominator $Z(\theta)$
sums the numerator over valid assignments so their probabilities add to one.

For each selected scope $S$, the noisy NPM gives a
noisy count for each combination of attribute values. We adjust the
counts to be non-negative and to sum to the corresponding noisy total. Dividing the adjusted counts by their total gives an estimate
$\widehat p_S$ of the marginal distribution on $S$. To compute the corresponding marginal $p_{\theta,S}$ under the MRF, we sum the joint
probabilities over the attributes outside $S$. We fit the factor scores
so that the model marginals match the estimated marginals as closely
as possible, using the loss
\begin{equation*}
     L(\theta)=\tfrac12\sum_{S\in\mathcal S}
          \lVert p_{\theta,S}-\widehat p_S\rVert_2^2 .
\end{equation*}
Each squared norm sums the squared differences between the estimated and model probabilities
for the same combination of attribute values. Noise can make two measurements disagree about an attribute they share, so fitting balances their discrepancies.

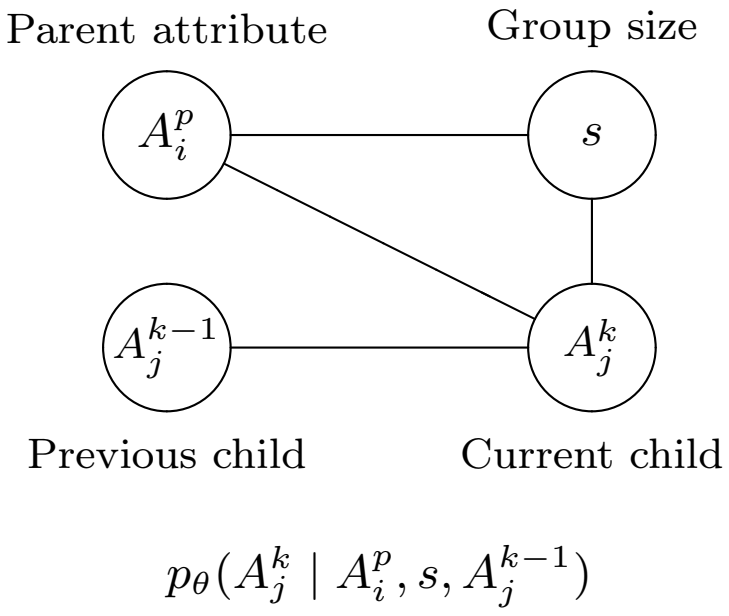
\begin{figure}[htbp]
  \centering
  \setlength{\unitlength}{1pt}
  \begin{picture}(176,124)
    \put(48,115){\makebox(0,0){\small Parent attribute}}
    \put(128,115){\makebox(0,0){\small Group size}}
    \put(48,35){\makebox(0,0){\small Previous child}}
    \put(128,35){\makebox(0,0){\small Current child}}
    \put(48,95){\circle{24}}
    \put(128,95){\circle{24}}
    \put(48,55){\circle{24}}
    \put(128,55){\circle{24}}
    \put(48,95){\makebox(0,0){$A_i^p$}}
    \put(128,95){\makebox(0,0){$s$}}
    \put(48,55){\makebox(0,0){\small$A_j^{k-1}$}}
    \put(128,55){\makebox(0,0){\small$A_j^k$}}
    \put(60,95){\line(1,0){56}}
    \put(128,83){\line(0,-1){16}}
    \put(60,55){\line(1,0){56}}
    \put(58.73,89.64){\line(2,-1){58.54}}
    \put(88,12){\makebox(0,0){$p_\theta(A_j^k\mid A_i^p,s,A_j^{k-1})$}}
  \end{picture}
  \caption{Sampling $A_j^k$ in the current child tuple. Each lower node represents the same attribute in a different tuple of $\child$.}
  \label{fig:relational-mrf}
  % \vspace{-1\baselineskip}
\end{figure}

Figure~\ref{fig:relational-mrf} shows
how we generate one child attribute given values already synthesized in
its group. Let $p$ denote a parent record in $\parent$ and $s$ its number
of child records in $\child$. Subscripts identify attributes and
superscripts identify records: $A_i^p$ is attribute $A_i$ of parent record $p$, and $A_j^k$ is attribute $A_j$ of its $k$th child.
Each edge in the figure represents a factor with a
two-attribute scope. For instance, the lower edge has scope $S=\{A_j^{k-1},A_j^k\}$, so its fitted score depends on the pair of values taken by the same attribute in two children. As in PrivPetal \citep{PrivPetal}, we hold the known values fixed to compare possible
values of $A_j^k$. Only factors whose scope contains $A_j^k$ can then change the relative probabilities of
these possibilities. Combining their scores and normalizing over the possible current values gives
$p_\theta(A_j^k\mid A_i^p,s,A_j^{k-1})$. We sample from this conditional distribution to predict
attribute $A_j$ in child record $k$. The next section describes how we select useful marginals for each target attribute.

\subsection{Selecting Useful Marginals}
\label{sec:selecting_marginals}
For each target attribute $A_i$, the algorithm fits a MRF and uses it to sample $A_i$ conditioned on the set of attributes already synthesized $\attributes_{\text{syn}}$. However, using not all attributes in $\attributes_{\text{syn}}$ contribute equally towards predicting $A_i$. Furthermore, conditioning on all $A_j \in \attributes_{\text{syn}}$ will leave less privacy budget for next measurements while at the same time, marginals computed over large $\attributes_{\text{syn}}$ also accumulate more noise across their cells. In our algorithm we deploy three metrics for selecting useful marginals:

\subsubsection{$\boldsymbol{\lambda}$\textbf{-usefulness For Marginal Eligibility}}

We adopt the $\lambda$-usefulness criterion \citep{PrivBayes} to assess whether a candidate marginal has enough estimated mass per cell to warrant measurement. For a candidate attribute scope $S$, let $\bar n_S$ be the
sum of the reconciled noisy group counts over the group sizes applicable to $S$, and let $m_S$ be the total number of cells in the full marginal
across the corresponding size bins. Let $\sigma_S$ denote the per-cell standard deviation of the Gaussian noise in the prospective full
aggregate measurement. The server considers $S$ eligible only if
\[
    \frac{\bar n_S}{m_S}
    \geq \lambda \sqrt{\frac{2}{\pi}}\,\sigma_S .
\]
The LHS estimates the average count per cell, while
$\sqrt{2/\pi}\,\sigma_S$ is the expected absolute noise per cell. The server applies this test
when selecting initial marginals and before requesting a noisy projection for an uncached refinement candidate. The test uses the
previously released group-size histogram and public parameters, so it requires no additional privacy budget. It is a tunable hyperparameter in our experiments.

\subsubsection{$\boldsymbol{R}$\textbf{-score For Marginal Screening}}

When synthesizing an attribute $A_i$, we use the $R$-score to
quantify its dependency on each candidate conditioning attribute $A_j \in \attributes_{\text{syn}}$. For groups of size $s$, let $\widetilde{M}_{ij,s}$ be the noisy two-way marginal over $\{A_i,A_j\}$, and let $\widetilde{M}_{i,s}$ and $\widetilde{M}_{j,s}$ be the corresponding noisy one-way marginals. If $A_i$ and $A_j$ are independent within groups of size $s$, the expected two-way marginal is
\[
M_{ij,s}^{\mathrm{ind}}
  = \frac{M_{i,s}\otimes M_{j,s}}{n_s},
\]
where $n_s$ is the number of groups of size $s$. Using the noisy marginals and the noisy group count $\widetilde{n}_s$, we compute the per-size $R$-score as
\begin{equation}
\label{eq:per_size_r_score}
\widetilde{R}_{ij,s}^2 =
\left\|
  \widetilde{M}_{ij,s}
  - \frac{\widetilde{M}_{i,s}\otimes\widetilde{M}_{j,s}}
         {\widetilde{n}_s}
\right\|_2^2 .
\end{equation}

With centralized access to the data, PrivPetal \citep{PrivPetal} computes the $L_1$ dependency score from the exact marginals before adding noise to the score. In our federated setting, the server receives noisy marginals and group counts. We use a \textbf{\textit{squared $L_2$ score}} because it admits a tractable bias correction from these
measurements.

Let $d_{ij}$ be the number of cells in $M_{ij,s}$, and let
$\sigma_{ij,s}^2$ be the noise variance per cell. Under zero-mean additive Gaussian noise,
\[
\mathbb{E}\!\left[\|\widetilde{M}_{ij,s}\|_2^2\right]
  - \|M_{ij,s}\|_2^2
  = d_{ij}\sigma_{ij,s}^2 .
\]
The same identity applies to each one-way marginal, using its own
cell count and noise variance.

For the $L_1$ score, even if $M_{ij,s}^{\mathrm{ind}}$ is known exactly, the bias from using the noisy joint marginal is
\[
\mathbb{E}\!\left[
  \|\widetilde{M}_{ij,s}-M_{ij,s}^{\mathrm{ind}}\|_1
\right]
-
\|M_{ij,s}-M_{ij,s}^{\mathrm{ind}}\|_1 .
\]
If $M_{ij,s}=M_{ij,s}^{\mathrm{ind}}$, this bias is
$d_{ij}\sigma_{ij,s}\sqrt{2/\pi}$. At fixed noise variance, it tends to zero as the absolute differences in all cells grow. The bias thus depends on the unknown differences between the true joint marginal and the marginal expected under independence.

Expanding Equation~(\ref{eq:per_size_r_score}) allows us to correct the squared-norm terms exactly in expectation and apply a second-order Taylor correction to the reciprocal terms involving the noisy group count. We derive the corrected per-size estimator in Appendix~\ref{appendix:unbias_r_score}.

% With centralized access to the data, PrivPetal \citep{PrivPetal} computes the $L_1$ dependency score from the exact marginals and then adds noise to the score. In our federated setting, the server receives noisy marginals and group counts. We use a squared $L_2$ score because it admits a tractable bias correction from these measurements. When we square a marginal entry with zero-mean noise,
% the squared value increases on average by the known noise variance. For the $L_1$ score, we take the absolute value of each difference between the joint count and the count expected under independence. The bias then depends on the true differences, which the server
% does not observe. Expanding Equation~(\ref{eq:per_size_r_score}) lets us correct the squared-norm terms exactly in expectation and apply a second-order Taylor correction to the terms involving the reciprocal of the noisy group count. We derive the corrected per-size estimator in Appendix~\ref{appendix:unbias_r_score}.
% Our formulation is a departure from PrivPetal \citep{PrivPetal} which uses $L_1$ score instead of $L_2$ score. But, in the federated setting, the server receives only noisy estimates. 

The cumulative corrected $R$-score over all group sizes is given by,

\begin{equation}
\label{eq:r-score}
    \widehat{R_{ij}^2} = \dfrac{1}{2}\sum_s \widehat{R_{ij,s}^2}.
\end{equation}

\subsubsection{$\boldsymbol{h}$\textbf{-score For MRF Refinement}}

The $h$-scores are used to rank candidate marginals by how far they depart from the current MRF so that they can be prioritized in subsequent refinement phase. For a candidate scope $S$ and group size $s$, let $M_{S,s}$ denote the marginal under consideration. For each value $x_S$ of the attributes in $S$, let $p_{S,s} (x_S)$ be the probability assigned to that value under the current MRF for groups of size $s$. If $\bar n_s$ is the reconciled noisy group count, then
\[
    \nu_{S,s} (x_{S}) = \bar n_s \, p_{S,s}(x_S)
\]
For a candidate whose full noisy marginal is already cached, the server computes
\begin{equation}
\label{eq:h_score_cached}
    h_{\mathrm{cached}} (S) = \sum_s \| \widetilde{M}_{S,s} - \nu_{S,s} \|_1.
\end{equation}

This is the same $h$-score computation as PrivPetal \citep{PrivPetal}. 

For a candidate scope $S$ whose full marginal is unavailable, the server computes
\begin{equation}
\label{eq:h_score_noncached}
    \widehat{h^2}_{\mathrm{new}}(S) = \sum_s \left ( \left  \| \widetilde{M}^{\mathbb{P}}_{S,s} - \nu_{S,s} \mathbb{P}_S  \right \|_2^2 - r_S\sigma^2_{S,s}
    \right ).
\end{equation}
% Here, $\widetilde{M}^{\mathbb{P}}_{S,s}$ is a fresh noisy projection of the full marginal, $\nu_{S,s} \mathbb{P}_S$ is the current MRF's prediction under the same projection, $r_S$ is the number of projected coordinates, and $\sigma_{S,s}^2$ is the aggregate noise variance per coordinate. 
Here, the public projection matrix $\mathbb{P}_S$ combines the cell counts of the full marginal $M_{S,s}$ into a vector of $r_S$ weighted sums. Adding fresh noise to each coordinate gives the noisy projection $\widetilde{M}^{\mathbb{P}}_{S,s}$. The current MRF's prediction under the same projection is $\nu_{S,s}\mathbb{P}_S$, and $\sigma_{S,s}^2$ is the aggregate noise variance per coordinate.
The $h$-score in Equation~(\ref{eq:h_score_noncached}) is a design choice we made to make the algorithm compute efficient. Further details that establish $\widehat{h^2}_{\mathrm{new}}$ as unbiased estimator of $h$-score are available in Appendix~\ref{appendix:bias_corr_h_score}.

\begin{algorithm}
\small\raggedright
\caption{Federated PrivPetal}
\label{alg:1}
\begin{algorithmic}[1]
\Require Client tables $(\parent_c,\child_c)_{c=1}^K$, shared schema, child cap $N$, federated setting (local/central DP), privacy budget $(\varepsilon,\delta)$
\State {\color{red} \Call{ClipChildrenPerParent}{$\parent_c,\child_c,N$} at each $c$}
\State $N_f\gets 0$ for each release family $f$ \Comment{records \# of releases/family}
\State {\color{red} $(\tilde n_s)_s\gets\Call{DPEstimates}{\text{size histogram}}$} \Comment{Calling Algorithm~\ref{alg:3}}
\State $(\bar n_s)_s\gets\Call{RoundSizeCounts}{(\max\{0,\tilde n_s\})_s}$
\If{$\sum_s\bar n_s=0$} \State \Return empty relations \EndIf
\For{each distinct projected dependency query $q$}
 \State {\color{red} $\tilde q\gets\Call{DPEstimates}{q}$}
\EndFor
\For{each eligible pair $(A_i,A_j)$}
  \State $\widehat{R^2_{ij}}\gets\max\bigl\{0,\tfrac12
    \sum_{s:\tilde n_s>\tau}\widehat{R^2_{ij,s}}\bigr\}$
\EndFor
\For{each scope family $\mathcal F$ and target $A_i$}
  \State $\mathcal U \gets \{S \in \mathcal F \mid A_i \in S
    \text{ and } S \text{ is } \lambda\text{-useful}\}$
  \If{$\mathcal U \ne \varnothing$}
    \State $S \gets \Call{SelectBestScope}{A_i,\mathcal U}$
    \State {\color{red} \Call{Acquire}{$S$}}
  \EndIf
\EndFor
% \For{each scope family $\mathcal F$ and target $A_i$}
%   \State $S\gets\Call{SelectBestScope}{A_i,\mathcal F}$
%   \State {\color{red} \Call{Acquire}{$S$}}
% \EndFor
\State $\mathcal A_{\rm syn}\gets\{\text{parent attributes}\}\cup\{s\}$
\State $p_\theta\gets\Call{LearnMRF}{\mathcal A_{\rm syn},0}$ \Comment{Calling Algorithm~\ref{alg:2}}
\State $\parent_{\rm syn}\gets\sum_s\bar n_s$ draws of $(p,s)$ from $p_\theta$
\State Allocate $s$ child rows in $\child_{\rm syn}$ per $(p,s)\in\parent_{\rm syn}$
\For{$k=1,\ldots,\text{largest sampled size}$}
  \State $U\gets\{\text{attributes of child }k\}$ \Comment{unsampled attributes}
  \While{$U\ne\varnothing$}
    \State $A_j^k\gets\Call{SelectTarget}{U,\mathcal A_{\rm syn}}$
    \State $T\gets\Call{SelectConditions}{A_j^k,\mathcal A_{\rm syn}\setminus\{s\}}$
    \State $p_\theta\gets\Call{LearnMRF}{\{A_j^k,s\}\cup T,k}$
    \For{$(p,s)\in\parent_{\rm syn}$ with $s\ge k$}
      \State $\child_{\rm syn}[p,k].A_j\sim p_\theta(A_j^k\mid s,x_T)$
    \EndFor
    \State $\mathcal A_{\rm syn}\gets\mathcal A_{\rm syn}\cup\{A_j^k\}$, $\;U\gets U\setminus\{A_j^k\}$
  \EndWhile
\EndFor
\State \Return \Call{AssignKeysAndLink}{$\parent_{\rm syn},\child_{\rm syn}$}
\end{algorithmic}
\end{algorithm}

\subsection{Proposed Federated PrivPetal}
\label{sec:fed_priv_petal}

\begin{figure*}[t]
    \centering
    \includegraphics[width=0.75\linewidth]{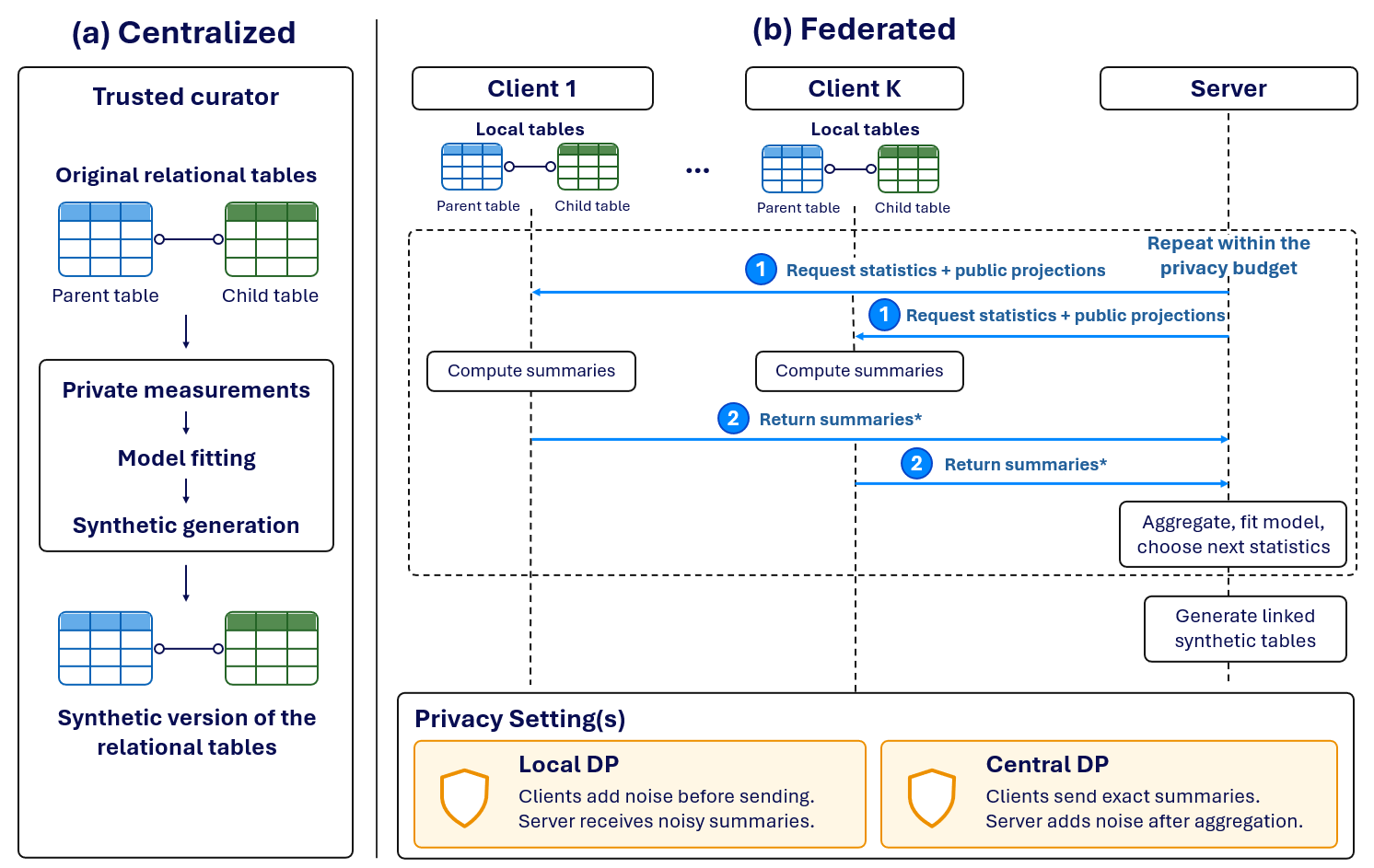}
    \caption{C\textit{ommunication flow for original PrivPetal \citep{PrivPetal} algorithm and its federated adaptations}. The server requests statistics which the clients compute locally, and the resulting statistics get aggregated on the server end. The “local DP” setting denotes client-side noise perturbation, whereas “central DP” involves perturbation after aggregation at a trusted server.}
    \vspace{-1.25\baselineskip}
    \label{fig:comms_diagram}
\end{figure*}

Federated PrivPetal generates a synthetic parent relation and its linked
child relation from groups held across clients. Figure~\ref{fig:comms_diagram}(a) shows the
centralized procedure: a trusted curator measures the marginals over original relations,
fits the model, and generates synthetic relations. In Figure~\ref{fig:comms_diagram}(b), each client keeps its relations locally. Each parent
and all children that reference it reside at the same client, so that
client can compute a group's entire contribution to an NPM (Section~\ref{sec:npms}). The server combines the measurements of the clients, fits the
MRFs (Section~\ref{sec:mrfs}), and uses the scores in (Section~\ref{sec:selecting_marginals}) to choose the best among the marginals for fitting the MRFs. Algorithm~\ref{alg:1} outlines implementation of our algorithm (\textcolor{red}{red} highlights steps that run at the clients or may request a fresh measurement from them). We provide further details for the algorithm in Appendix~\ref{appendix:fedprivpetal_implementation}.

\paragraph{Requesting and aggregating over the measurements.}
The two numbered arrows in Figure~\ref{fig:comms_diagram}(b) describe one exchange. In
step~1, the server specifies the statistic to compute. For an NPM, the
request identifies the attribute scope and how to group the counts by size. For a projected marginal, the server also specifies the public projection: a shared rule for combining cells of the marginal into a compressed vector. Each client applies the same request to its local groups.
In step~2, the clients return their summaries, and the server aggregates over their corresponding entries. The group weights in Section~\ref{sec:npms} are computed within each group, so summing the local NPMs gives the NPM of the pooled groups before noise is taken into account.

The two federated settings differ in where noise enters this exchange. In the local federated setting (local/central DP), each client adds Gaussian noise before returning
its summary. In the central federated setting (local/central DP), each client returns its exact summary to the trusted server, which sums the responses and adds
Gaussian noise once to the aggregate. In both settings, the statistics used for marginal selection and model fitting are noisy. The server
retains each released measurement so it can reuse it in later fits. Each new measurement requires initiating another exchange and incurs cost on the privacy budget. We optimized our implementation to ensure that computing a score or refitting a model using measurements already released requires no further client response and as such does not draw on the privacy budget.

\paragraph{Measuring group sizes and dependencies.}
Before measurement, the clients apply the common bound $N$ on the number of retained children per parent. The server asks each client send a noisy summary of the parent grouped by the number of children associated with them. This forms the group-size histogram. The server obtains a noisy aggregate histogram through the exchange in Figure~\ref{fig:comms_diagram}(b). Because noise can produce fractional or negative counts,
the server replaces negative entries with zero and rounds the counts so
that their sum equals the rounded total after this adjustment. It generates one synthetic parent record for each parent represented by that total. 

Following PrivPetal \citep{PrivPetal}, we apply the $\lambda$-usefulness criterion (Section~\ref{sec:selecting_marginals}) when choosing initial NPMs. The server uses the reconciled group-size histogram to estimate the average count per cell of each candidate marginal. A candidate passes if this estimate is at least $\lambda$ times the expected absolute noise per cell in the full aggregate measurement. The server also obtains the noisy summaries needed for the $R$-scores, which guide the choice among eligible scopes by estimating attribute dependencies across group sizes. The initial measurements cover the three kinds of dependence. Scopes within a parent or a child record describe
inter-attribute dependence. Scopes combining a parent attribute with a
child attribute describe inter-relational dependence. Scopes involving
distinct children of the same parent describe intra-group dependence. The server retains each selected noisy NPM. If a smaller marginal can be obtained by summing over an attribute in a released NPM, the server derives it directly from the cached NPM.

\paragraph{Generating synthetic records using MRFs.}
The server uses the initial noisy measurements of parent attributes and group size to fit an MRF as described in Section~\ref{sec:mrfs}. Each draw from this model produces a synthetic parent record together with the number of children $s$ to generate for it. Sampling them jointly helps preserve relationships such as differences in the number of orders placed by customers in different membership tiers. The server repeats this draw once for each parent counted in the adjusted group-size histogram.

The server then generates children sequentially, one position at a time. At position
$k$, it considers only synthetic parents whose sampled size satisfies
$s\geq k$. Within that position, it uses the $R$-scores to choose the next
child attribute and a limited set of already generated attributes on
which to condition. These can include parent attributes, other
attributes already generated for the target child record, and attributes of
previously generated children in the group.

For each target attribute, the server fits an MRF to the relevant
released marginals. It then uses the $h$-scores to identify scopes
where the current model fits poorly. If a full noisy marginal is
already available, the server compares it directly with the model's
expected counts. For a candidate without a released marginal, the server can repeat steps 1 and 2 to obtain a fresh noisy projection if the candidate satisfies $\lambda$-usefulness. It compares this projection with the same projection of
the model's expected counts. The server requests full noisy NPMs for selected candidates within the remaining measurement allowance (which depends on the privacy budget), adds them to the fit, and
updates the model. Thus the $R$-score helps choose which attributes to
consider together, while the $h$-score uses the current fit to decide
which additional measurements would help reproduce their distribution.

For each eligible parent, the server evaluates the fitted conditional
distribution at that group's size and previously generated values,
then samples the target child attribute. That value becomes available
when generating subsequent attributes. Once all attributes have been generated for the children, the server assigns each synthetic parent a new primary key and copies it into the foreign-key field of every child generated for that parent. A parent with sampled size zero remains in the parent relation with no referencing child records. The two linked synthetic relations form the output shown at the end of Figure~\ref{fig:comms_diagram}(b).

\section{Privacy Analysis}
\label{sec:privacy_analysis}

Let $\database=(\database_1,\ldots,\database_K)$ be the databases corresponding to $K$ clients. Client $k$ holds
a parent table $\parent_k$ and a child table $\child_k$. A \emph{group} comprises
one parent and all children that reference it, including the case where the parent has no children. Each group is associated with exactly one client. We call two inputs \emph{adjacent}, denoted $\database \sim \database'$, if
one is obtained from the other by adding or removing one group at a client.

The set of participating clients, their schema, maximum number of retrained children ($N$), group size bins, and query limits are fixed before execution and held constant across adjacent inputs. These settings are treated as public inputs, meaning that the privacy guarantee holds when they are known to the observer.

Our privacy guarantee follows from composing Gaussian mechanisms. The privacy cost of each measurement depends on the noise standard deviation and the sensitivity of the underlying query. Each query $q$ returns a vector of statistics, such as the counts in a group-size histogram. We define its $L_2$-sensitivity over adjacent databases $\database$ and $\database'$ as
% For a vector query $q$, let
\begin{equation*}
   \Delta_q=\sup_{\database\sim \database'}\|q(\database)-q(\database')\|_2.   
\end{equation*}
To compare and select candidate marginals to train the MRF models, the algorithm also uses a projected
vector of weighted sums of histogram cells. This vector is called a
\emph{projected marginal}. Let $h$ be the full histogram and $\mathbb{P}$ a public projection matrix. Each row $P_{i,:}$ specifies how one count in cell $i$ contributes to the projection $h \cdot \mathbb{P}$.

\begin{privacylemma}[Sensitivity of the measured queries]
\label{lem:fedprivpetal-sensitivity}
Under group-level add/remove adjacency, one protected a parent record and
its associated child records are added or removed at a single client. In the parent and child relations used to compute $q$, let $\tau_q$ be a public upper bound on the number of groups added or removed by this
change. In our single-foreign-key setting, the protected root is the
parent of exactly one group, so $\tau_q=1$.

If the remaining groups are unchanged and $q$ is the group-size
histogram or a full normalized permutation marginal, then
\begin{equation*}
    \Delta_q\le \tau_q.
\end{equation*}
Under the same assumption, if $q$ is a projected marginal, then
\begin{equation*}
\Delta_q\le \tau_q \max_i\lVert\mathbb{P}_{i,:}\rVert_2.    
\end{equation*}
\end{privacylemma}

\begin{proof}
First consider the addition of a single group $g$. Since adding $g$ changes exactly one bin of the group-size histogram by one
count, the change has $L_2$ norm $1$.

For an NPM query $q_S$ computed over an attribute scope $S$, let $r$
be the number of distinct child positions in $S$. An eligible group
$g$ with $s\ge r$ retained children contributes
$$
p_{g,S}=\frac{1}{(s)_r}\sum_{\pi}e_{g,S,\pi},
\qquad (s)_r=s(s-1)\cdots(s-r+1).
$$
Here, $\pi$ ranges over ordered selections of $r$ distinct children,
and $e_{g,S,\pi}$ is the unit vector for the resulting cell, including
its size bin when applicable. For $r=0$, there is one empty selection
and $(s)_0=1$. An ineligible group contributes the zero vector.

Let $p_{g,S,i}$ represent group $g$'s contribution to histogram cell
$i$ of an NPM on $S$. As these contributions are nonnegative and sum
to at most one, for a histogram with $m$ cells,
$$
\lVert p_{g,S}\rVert_2
= \sqrt{\sum_{i=1}^{m}p_{g,S,i}^2}
\le \sum_{i=1}^{m}p_{g,S,i}
\le 1.
$$

If the NPM is projected, the contribution of $g$ becomes
$$
p_{g,S}\mathbb{P}=\sum_{i=1}^{m}p_{g,S,i}\boldsymbol{u}_i,
$$
where $\boldsymbol{u}_i$ is the $i$th row of the projection matrix
$\mathbb{P}$ and specifies cell $i$'s contribution to the projected
response. Then
$$
\lVert p_{g,S}\mathbb{P}\rVert_2
\le \sum_{i=1}^{m}p_{g,S,i}\lVert\boldsymbol{u}_i\rVert_2
\le \max_{1\le i\le m}\lVert\boldsymbol{u}_i\rVert_2.
$$

Suppose $\database'$ is obtained from $\database$ by adding a new parent and
its associated child records. By assumption,
each group already in $\database$ has the same parent and child records in $\database'$, so its contribution to $q$ is the same in both inputs. Therefore, $q(\database')-q(\database)$ is the sum
of the contributions from the newly added groups.

Let $G$ be the set of these groups in the parent and child relations used to compute $q$, and let $v_g$ be the
contribution of group $g$ to $q$. Then
$$
\lVert q(\database')-q(\database)\rVert_2
=\lVert\sum_{g\in G}v_g \rVert_2
\le \sum_{g\in G}\lVert v_g\rVert_2.
$$

At most $\tau_q$ groups are added. For a group-size histogram or a
full NPM, each added group contributes a vector with $L_2$ norm at
most $1$. The total change therefore has $L_2$ norm at most $\tau_q$.
For a projected marginal, each group's contribution is bounded by
the largest row norm of $\mathbb{P}$, so the total change is bounded by
$\tau_q\max_i\lVert\mathbb{P}_{i,:}\rVert_2$.
% Removing the same groups reverses the query difference and gives
% the same bounds. Since the bounds hold for every pair of adjacent
% inputs, they also bound the sensitivity $\Delta_q$.
\end{proof}

For a fresh query $q$, client $c$ returns the following reply, with Gaussian noise drawn independently across clients and releases,

\[
\widetilde{q}_{c,q}=q(\database_c)+Z_{c,q}, \quad
Z_{c,q}\sim\mathcal N(0,\sigma_{c,q}^2 I).
\]

Given sensitivity bound $\Delta_q$,
$\sigma_{c,q}=\Delta_q/\mu_{c,q}$ gives a
$\mu_{c,q}$-Gaussian differentially private (GDP) mechanism
\cite{dong2022gdp}. The parameter $\mu$ bounds how well an observer can distinguish adjacent inputs, using two unit-variance
Gaussian distributions separated by $\mu$ as the reference. The
aggregated query at the server side has per-coordinate noise variance $\sum_c\sigma_{c,q}^2$.

For target $(\varepsilon,\delta)$, let $\mu_\star$ be the positive solution
of the equation
\begin{equation}
\label{eq:fedprivpetal-gdp}
 \Phi\!\left(\frac{\mu_\star}{2}-\frac{\varepsilon}{\mu_\star}\right)
 -e^\varepsilon\Phi\!\left(-\frac{\mu_\star}{2}-\frac{\varepsilon}{\mu_\star}\right)
 =\delta,
\end{equation}
where $\Phi$ is the standard normal CDF. This gives the exact conversion from $\mu_\star$-GDP to $(\varepsilon,\delta)$-DP \cite{dong2022gdp}.The GDP privacy cost of a fresh release is
$\mu_{c,q}^2=(\Delta_q/\sigma_{c,q})^2$. The cumulative cost at each
client is bounded by $\mu_\star^2$. 

A \emph{release family} $f$ groups measurements with the same purpose, for example, dependency estimation. Each fresh reply counts as one release. Reusing a previously released marginal incurs no
additional privacy cost. For each family $f$, let $B_f$ be the maximum number of fresh replies
per client and $w_f$ the fraction of the total privacy cost allocated
to that family, with $\sum_f w_f=1$. For a family with $w_f>0$ and
$B_f>0$, each fresh reply $q$ from client $c$ has privacy cost
$$
\mu_{c,q}^2 = \frac{w_f}{B_f}\mu_\star^2.
$$

\begin{privacylemma}[Bound on cumulative privacy cost]
\label{lem:fedprivpetal-cost}
At any step of the algorithm, let $Q_{c,f}$ index the fresh replies
that client $c$ has sent in family $f$ up to that step. In every
execution, the cumulative privacy cost for each client $c$ satisfies
\begin{equation*}
\sum_f \sum_{q\in Q_{c,f}} \mu_{c,q}^2 \le \mu_\star^2.    
\end{equation*}
\end{privacylemma}

\begin{proof}
Fix a client $c$ and a step of the algorithm. For each family $f$
that issues releases, $|Q_{c,f}|\le B_f$, so
\begin{equation*}
\sum_{q\in Q_{c,f}} \mu_{c,q}^2
= |Q_{c,f}| \frac{w_f}{B_f}\mu_\star^2
\le w_f\mu_\star^2.    
\end{equation*}
A family that issues no releases contributes zero. Summing over
all families gives
\begin{equation*}
\sum_f \sum_{q\in Q_{c,f}} \mu_{c,q}^2
\le \mu_\star^2 \sum_f w_f
= \mu_\star^2.    
\end{equation*}
\end{proof}

% A \emph{release family} $(f)$ groups measurements with the same purpose,
% such as dependency estimation or refinement screening. A release accounts for a fresh measurement and not the re-use of the marginals already released in response to earlier queries to the clients. For release family $f$, let $B_f$ denote the upper bound on the number of releases and $w_f$ the fraction of the total cost allocated to
% that family, with $\sum_f w_f=1$. For a family with
% positive allocation and $B_f>0$, this sets
% \[
%  \mu_f^2=\Big(\frac{w_f}{B_f}\Big) \mu_\star^2.
% \]

% \begin{privacylemma}[Bound on the cumulative privacy]
% \label{lem:fedprivpetal-cost}
% For each client $c$, the aggregate privacy cost $\mu_{c,q}^2$ over $f$ release families for fresh releases is at most $\mu_{\star}^2$ for any step in the algorithm.
% \end{privacylemma}

% \begin{proof}
% Let $Q_{c,f}$ be the queries in family $f$ for which client $c$
% sends a fresh reply. Each reply has privacy cost
% $\mu_{c,q}^2 = w_f\mu_\star^2/B_f$. Since $|Q_{c,f}|\le B_f$,
% the total cost for family $f$ satisfies
% \begin{align*}
%   \sum_{q\in Q_{c,f}}\mu_{c,q}^2
%   &\le B_f\frac{w_f\mu_\star^2}{B_f}
%    = w_f\mu_\star^2.
% \end{align*}
% Summing over all query families gives the total privacy cost for
% client $c$,
% \begin{align*}
%   \sum_f\sum_{q\in Q_{c,f}}\mu_{c,q}^2
%   &\le \sum_f w_f\mu_\star^2
%    = \mu_\star^2\sum_f w_f
%   \le \mu_\star^2.
% \end{align*}
% \end{proof}

\begin{privacytheorem}[End-to-End $(\varepsilon,\delta)$-Differential Privacy]
Under group-level add/remove adjacency, the synthetic relations and the noisy measurements used to generate them jointly satisfy $(\varepsilon,\delta)$-DP. These measurements are the perturbed client replies in local DP and the perturbed aggregates released by the trusted server in central DP.
% Under our assumed group-level add/remove adjacency, the noisy releases
% received by the server from the clients and the synthetic relations generated
% from those releases jointly satisfy $(\varepsilon,\delta)$-differential privacy.   
\end{privacytheorem}

\begin{proof}
Let $\database$ and $\database'$ be neighboring databases that differ by one group
at client $c^\ast$. The server uses cached noisy releases
to decide which query to ask next. To bound the privacy cost of
one step, we fix the earlier releases and the query $q$ selected at that step. Under $\database$ and $\database'$, every client other than $c^\ast$
computes the same release in response to $q$ and adds independent noise with the same distribution. For client $c^\ast$, Lemma~\ref{lem:fedprivpetal-sensitivity}
bounds how much the answer can change. The Gaussian noise added
by that client makes its reply $\mu_{c^\ast,q}$-GDP.

This bound applies to each reply from $c^\ast$, whichever queries
the server selects. Lemma~\ref{lem:fedprivpetal-cost} ensures
that the sum of the squared parameters $\mu_{c^\ast,q}^2$ is at
most $\mu_\star^2$ in every run. By adaptive GDP composition~\cite{smith2022adaptivegdp}, all noisy releases received by the server therefore satisfy $\mu_\star$-GDP. This implies $(\varepsilon,\delta)$-differential privacy. Generating the synthetic relations from the noisy releases is then just post-processing, so the same guarantees applies to the synthetic database.
\end{proof}

\section{Results}
\label{sec:results}

In this section, we evaluate how well our proposed methods preserve distributions and relationships in data held across clients under different privacy budgets and federated settings.

% In this section, we empirically evaluate our proposed methods for federated relational data synthesis. We examine how faithfully the synthetic data reproduce the distributions and relationships in the original data dispersed across multiple clients under different privacy budgets and federated settings.

\subsection{Experimental Setup}
\label{sec:experimental_setup}
\paragraph{Datasets} We use following datasets in our experiments:
\begin{itemize}[leftmargin=2em,nosep]
    \item \textit{California} \citep{California}: We use the pre-processed  California dataset from PrivPetal \citep{PrivPetal} paper \footnote{\url{https://github.com/caicre/PrivPetal}}. 
    \item \textit{AirBnB} \citep{Airbnb}:
     We construct the \texttt{user}--\texttt{session} relations from the AirBnB New User Bookings database and cap each user’s session count at 20. To avoid an artificial peak at the cut-off, we retain all users with 1–19 sessions and randomly sample users with at least 20 sessions, keeping 20 sessions per sampled user uniformly at random. 
    \item \textit{Instacart} \citep{Instacart}: We use two subsets of Instacart to reduce computational cost. \textit{Instacart (2R)} links \texttt{order\_products} to \texttt{orders} through \texttt{order\_id}. Its privacy unit is an order and its associated order products. Instacart (3R) also includes the \texttt{users} relation where each order is linked to its user through \texttt{user\_id}. Its privacy unit is a user and all of their retained orders and order products. We apply Lemma~\ref{lem:fedprivpetal-sensitivity} with $\tau_q=1$ on the \texttt{users}–\texttt{orders} edge and $\tau_q=C$ on the \texttt{orders}–\texttt{order\_products} edge, since removing one user affects at most $C$ order groups, where $C$ is the public cap on retained orders per user.
\end{itemize}

Other specifications of the datasets are listed in Table~\ref{tab:datasets}. 

\paragraph{Baseline} Although there exist other approaches for multi-relational data synthesis beyond PrivPetal, such as PrivLava \citep{PrivLava} and ClavaDDPM \citep{ClavaDDPM}, there exists no federated implementation for them. Similarly, HeteroFedSyn \citep{heterofedsyn} and FLAIM \citep{FLAIM} allow federated data synthesis but their use is restricted to single-table relations. To the best of our knowledge, no existing marginal-based synthesis method directly supports private synthesis of multi-relational database in the federated setting. Therefore, we chose to use centralized PrivPetal \citep{PrivPetal} as our baseline as it allows us to assess the impact of switching from centralized data access to the federated setting. 

\paragraph{Privacy Parameters} 
We use $(\varepsilon,\delta)$-DP in our experiments. We maintain $\delta < \tfrac{1}{|N_I|}$ where $N_I$ represents number of records in the farthest secondary relation (for example, in case of Instacart $(\texttt{user} \rightarrow \texttt{orders} \rightarrow \texttt{order\_products})$, $N_I$ is the cardinality of $\texttt{order\_products}$ relation. We evaluate the models for $\varepsilon = \{0.25, 1, 5\}$ in our experiments. Distributing privacy budget across different measurement families may vary with the choice of dataset. We provide the specifications for privacy budget allocation for the datasets used in our experiments in Appendix~\ref{appendix:exp_suppliment}.

\subsection{Metrics}

\paragraph{Relative Query Error (RQE)}

We assess the statistical utility of the synthetic data using a fixed collection of count queries computed over the multi-relation database. These queries evaluate whether synthetic data reproduces counts based on parent attributes, number of associated child records, and the attributes of those children. Thus, RQE helps evaluate inter-table and intra-group relationships in synthetic data.

Each query, $Q(r,P_R,c,\{P_i\}_{i=1}^{c})$ counts the number of records in the database, based on 3 criteria: (i) the number of associated child records meets a specified group-size condition; (ii) the parent record satisfies a predicate $P_R$ on its attributes; and (iii) the parent include at least $c$ distinct children such that each child record satisfies a corresponding predicate in $\{P_i\}_{i=1}^{c}$. In our experiments, we use $c = \{1,2\}$ and randomly selected group-size intervals. 

Attributes for each predicate are selected randomly without repetition. For each selected attribute $A$, a subset $S_A$ is randomly drawn from its domain $\mathcal{X}_A$. A record $t$ satisfied the predicate when $t[A] \in S_A$ for every selected attribute. We select $S_A$ such that it satisfies
\begin{equation*}
    |S_A| = \max \Big ( 1, \Big \lfloor \rho^{1/k} |\mathcal{X}_A| \Big \rfloor \Big ),
\end{equation*}
where $k = (c+1)a$ such that $c$ is the number of child records and $a$ is the number of attributes per predicate, and $\rho$ the target selectivity for the attributes. We generate a set of $10$K queries across $c \in \{1,2\}$ and $a \in \{1,2\}$. The relative query error (RQE) is defined as,
\begin{equation}
    \mathcal{E}_{\text{RQE}} = \dfrac{|(N_r/N_s)\hat{Q} - Q|}{\max(Q, 0.01 N_r)}.
\end{equation}
Here, $N_r$ is the number of real parent records and $N_s$ is the number of synthetic parent records. $\hat{Q}$ and $Q$ denote query responses for synthetic and real data respectively. Following PrivPetal \cite{PrivPetal}, we scale the synthetic count to the real parent population size so that the error reflects the fraction of parents satisfying the query. The denominator stabilizes error for small or zero real answers. We report the median RQE across $10,000$ queries, with lower values indicating that the synthetic data closely follows the original data distribution.

\paragraph{Wasserstein-Based Structural Fidelity Error}

We complement RQE with mean parent-child pairwise error ($\mathcal{E}_W$) which evaluates how closely synthetic data preserves joint distributions of attributes (inter-attribute correlations) within each relation. For every pair of modeled attributes, $A,B$ in relation $R$, we compute a normalized Wasserstein distance between their real and synthetic joint distributions.
    \begin{equation*}
        \mathcal{E}_R = \dfrac{1}{\mathcal{A}_R} \sum_{(A,B) \in \mathcal{A}_R} W_{\text{norm}} \Big( f_R^{A,B}, \widehat{f_R^{A,B}} \Big),  
    \end{equation*}
    where $\mathcal{A}$ is a set of all unordered attribute pairs in relation $R$.
    Then, 
    \begin{equation}
        \mathcal{E}_W = \dfrac{\mathcal{E}_{R: \text{parent}} + \mathcal{E}_{R: \text{child}}}{2}.
    \end{equation}
    
\paragraph{Utility in Machine Learning Downstream Tasks}

We assess the performance degradation caused by different synthesis methods using Train on Synthetic, Test of Real (TSTR) protocol as advocated by prior works \citep{DBLP:conf/ccs/0002L25,DBLP:journals/corr/abs-2205-03257}. We train a machine learning model on the synthetic dataset and evaluate the model's utility on a held-out subset of the real data. As a reference, we train a model on the real data and evaluate it on the same held-out test set. This yields the Train on Real, Test on Real (TRTR) baseline. The difference between TSTR and TRTR indicates how closely the synthetic data can preserve the predictive utility of the real data. 

\begin{figure*}
    \centering
\includegraphics[width=\linewidth]{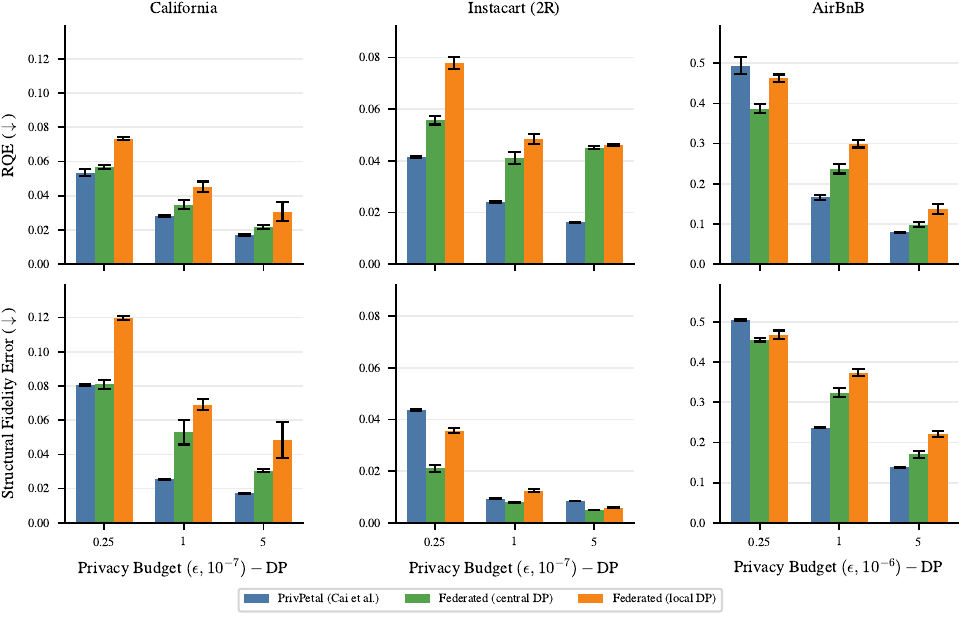}
    \caption{\textit{Performance of centralized and federated PrivPetal across three datasets.} We compare the performance of federated central and local DP methods with centralized PrivPetal at $\varepsilon \in \{0.25,1,5\}$. Bars show average over five runs per setting with $\pm 1$ standard error. Federated (central DP) achieves lower median RQE
    (top) and structural fidelity error (bottom) than
    federated (local DP) across all three datasets and
    privacy budgets.}
    \label{fig:figure1_all_datasets}
    % \vspace{-1.25\baselineskip}
\end{figure*}

\subsection{Evaluation Across Different Datasets}

We begin by asking how much relational utility our protocol retains when the data remain distributed across clients. Following HeteroFedSyn’s \citep{heterofedsyn} use of a centralized synthesis algorithm as a reference, we compare our federated methods with PrivPetal \citep{PrivPetal}, which has access to the pooled relational database. This comparison matters because a relational synthesis algorithm must preserve both the associations among attributes within a relation and the relationships among records linked by foreign keys. Figure~\ref{fig:figure1_all_datasets} reports median RQE for queries over linked relations alongside structural fidelity error within individual relations. We evaluate both metrics for California, Instacart, and AirBnB-C datasets across different privacy budgets comparing two versions of our protocol: one that adds noise after aggregating client statistics, the \textit{federated (central DP)} setting, and one in which each client adds noise before aggregation, \textit{federated (local DP)} setting. Across all three datasets and privacy budgets, federated (central DP) method achieves lower median RQE and lower structural fidelity error than the federated (local DP) method. Increasing the privacy budget reduces structural fidelity error for both federated methods on every dataset. The corresponding gains in RQE are clearest on California and AirBnB-C. On Instacart, RQE changes little for either federated method between $\varepsilon=1$ and $\varepsilon=5$,
despite improvements in structural fidelity. At $\varepsilon=0.25$, both federated methods achieve lower structural fidelity error than centralized PrivPetal on Instacart and AirBnB-C. On the latter, this improvement also extends to median RQE. 
In Table~\ref{tab:datasets}, we observe that AirBnB-C has the
smallest parent population among the two-relation
datasets, while Instacart exhibits the greatest
diversity in group sizes. These characteristics may
increase the sensitivity of dependency estimation to
privacy noise, making the relative performance of
the methods more sensitive to differences in
measurement selection under stringent privacy budgets.

\subsection{Evaluating Performance Across Different Privacy Budgets}

\begin{figure}[!b]
    \centering
    \includegraphics[width=0.9\linewidth]{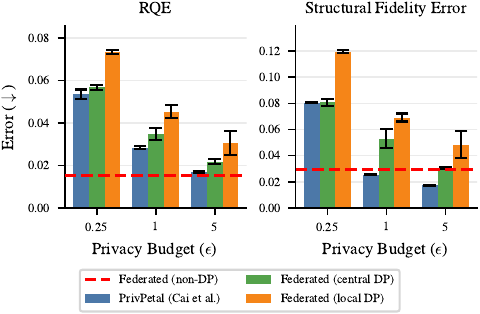}
    \caption{\textit{Effect of the privacy budget on centralized and federated PrivPetal}: Increasing $\varepsilon$ reduces median RQE and structural fidelity error for all three private methods. Across $\varepsilon \in \{0.25,1,5\}$, federated (central DP) comes closest to centralized PrivPetal on both metrics, with median RQE at most $30\%$ higher. The non-DP federated baseline has the lowest median RQE, yet its higher structural error than centralized PrivPetal suggests that federation can affect within-table fidelity even without privacy noise.}
    \vspace{-1.25\baselineskip}
    \label{fig:california_by_eps}
\end{figure}

On the California dataset, we evaluate PrivPetal \citep{PrivPetal} and our proposed federated methods at varying privacy budgets, $\varepsilon=\{0.25,1,5\}$. We measure RQE and structural fidelity error, with lower values indicating better performance. In Figure~\ref{fig:california_by_eps}, we observe that increasing the privacy budget reduces both errors across all three private methods. Our proposed federated approach with (central DP) comes closest to the PrivPetal baseline at both privacy budgets. Across all three budgets, our federated (central DP) method stays within $1.3\times$ PrivPetal’s median RQE, while our federated (local DP) method stays within $1.8\times$ its median RQE. The relative gap is larger for structural fidelity error. At $\varepsilon=5$, our federated (central DP) and federated (local DP) methods incur approximately $1.8\times$ and $2.8\times$ PrivPetal’s structural fidelity error, respectively. We also compare the private methods against a non-DP federated baseline in Figure~\ref{fig:california_by_eps}. The non-DP federated baseline attains the lowest median RQE. However, PrivPetal has lower structural fidelity error than all three federated methods. Because this gap persists even without privacy noise, adapting the synthesis procedure to the federated setting may affect single-relation fidelity even when relational query accuracy remains high.

\subsection{Evaluating Performance Across Different Number of Clients ($K$)}

\begin{figure}[htbp]
    \centering
    \includegraphics[width=0.9\linewidth]{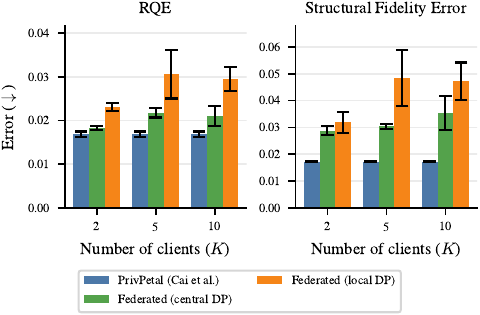}
    \caption{\textit{Effect of number of participating clients on the performance of federated PrivPetal}: We partition the California database uniformly across $K=\{2,5,10\}$ clients and evaluate all three methods at $(\varepsilon=5, \delta=10)$-DP. Federated (central DP) keeps median RQE within $1.3\times$ that of centralized PrivPetal across all $K$s. Federated (local DP) is more sensitive to client count, consistent with the accumulation of independently added noise when client statistics are aggregated. Bars show average over five runs $\pm 1$ standard error.}
    \vspace{-1.25\baselineskip}
    \label{fig:california_by_client_count}
\end{figure}

We partition the California dataset across \(K \in \{2,5,10\}\) clients, using the same partitioning strategy for each value of \(K\). We maintain uniform data distribution across all clients. As \(K\) increases, each client holds a smaller share of the data. We examine how this affects the performance of our proposed federated methods. As shown in Figure~\ref{fig:california_by_client_count}, our federated (central DP) method maintains a median RQE within $1.3\times$ that of centralized PrivPetal across all client counts, although its structural fidelity error increases as more clients participate. However, federated (local DP), shows more sensitivity to client count with both errors rising sharply from $K=2$ to $K=5$ clients.. This greater sensitivity to client count is consistent with the accumulation of noise when independently perturbed client statistics are combined. Since our federated (central DP) method adds noise after aggregation, it achieves lower error on both metrics at every $K$.

\subsection{Evaluating Performance Across Different Client-Wise Data Distributions}

We examine how the allocation of California households across five clients affects the quality of synthetic data. The \textit{uniform} partitioning assigns approximately equal numbers of households to each client at random. The \textit{skewed} partitioning retains random assignment but varies the client shares from 5\% to 40\%. The \textit{attribute-biased} partitioning instead makes assignment depend on the California’s Public Use Microdata Area (PUMA) attribute, so households with the same PUMA are more likely to reside on the same client. This reflects a setting in which clients serve different geographic areas and therefore have different distributions of households across PUMAs. As shown in Figure~\ref{fig:skewed_dist}, the skewed partition yields similar PUMA profiles across clients, although their shares of all households range from 5\% to 40\%. Under the attribute-biased partition (Figure~\ref{fig:attribute_skew_dist}), the proportion of households in each PUMA bin varies across clients, with some bins overrepresented relative to the uniform baseline.

\begin{figure}[htbp]
    \centering
    \includegraphics[width=0.9\linewidth]{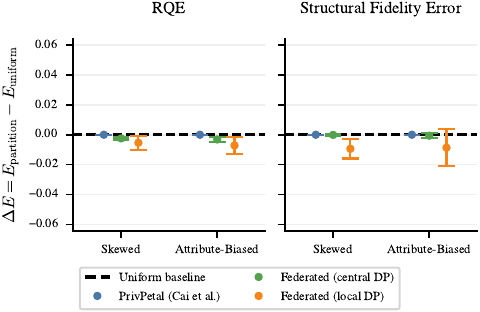}
    \caption{\textit{Effect of client partitioning on on the performance of federated PrivPetal}: At $\varepsilon=5$, we compare skewed and attribute-biased partitions of California households across five clients with a uniform partition. Points show average paired differences over five runs with $\pm 1$ standard error. Negative values indicate lower error than under the uniform partition. Under both partitions, federated (central DP) yields slightly lower median RQE and nearly unchanged structural fidelity error. Federated (local DP) varies more across runs, especially in structural fidelity error under attribute bias.}
    \vspace{-1.25\baselineskip}
    \label{fig:california_by_dist}
\end{figure}

At $\varepsilon=5$, we evaluate how the skewed and attribute-biased partitions affect median RQE and structural fidelity error on the California dataset. For each method, Figure~\ref{fig:california_by_dist} reports the mean paired difference from the uniform baseline. We compute each difference within the same run, so zero represents the uniform baseline and negative values indicate lower error under the non-uniform partition. Our federated (central DP) method is robust to both forms of client heterogeneity. Under both partitions, its median RQE decreases slightly, while its structural fidelity error remains nearly unchanged. This stability is consistent with aggregating counts before adding noise in federated (central DP) implementation, since redistributing parent records changes each client’s contribution but preserves the pooled counts. Our federated (local DP) method also yields lower average errors under both non-uniform partitions, though it exhibits more variance across runs, particularly for structural fidelity under attribute bias.

\begin{figure}[htbp]
    \centering
    \includegraphics[width=0.7\linewidth]{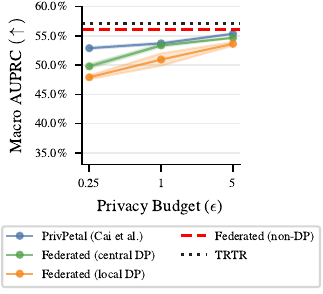}
    \caption{\textit{ Classification utility of synthetic California data}: We train class-weighted gradient boosting classifiers on synthetic data and evaluate them on the held-out real test data. The plot depicts average macro AUPRC over five runs, with shaded region indicating $\pm 1$ standard error. Macro AUPRC declines for all private methods as the privacy budget tightens. At $\varepsilon=5$, federated (central DP) scores within one percentage point of centralized PrivPetal and 2.5 percentage points below the real-data baseline (TRTR).}
    \vspace{-1.25\baselineskip}
    \label{fig:macro_auprc}
\end{figure}

\begin{figure*}
    \centering
    \includegraphics[width=\linewidth]{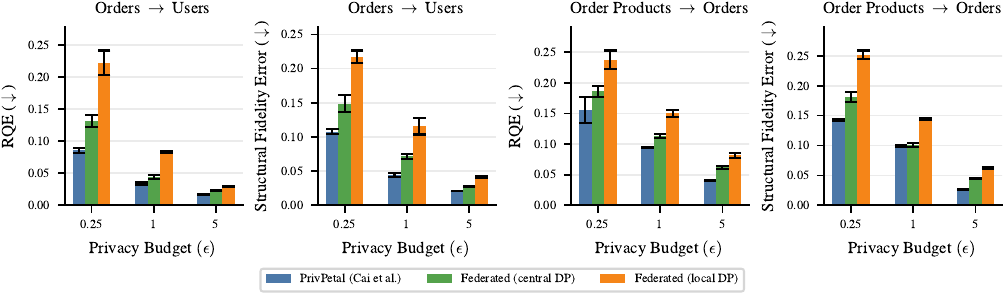}
    \caption{\textit{Assessing synthetic data fidelity across a 3-table foreign-key chain}: On Instacart (3R), we evaluate the \texttt{users}--\texttt{order} and \texttt{order}--\texttt{order\_products} pairs separately at $\varepsilon \in \{0.25,1,5\}$, using a distinct query workload for each pair. For both parent-child pairs, median RQE and structural
    fidelity error decrease with increasing $\varepsilon$
    across all three methods. Even at $\varepsilon=0.25$,
    federated (central DP) achieves lower errors than
    federated (local DP) on both pairs, while centralized
    PrivPetal \citep{PrivPetal} achieves the lowest errors.
    The gap in median RQE between the two federated methods
    is particularly pronounced for the \texttt{users}--%
    \texttt{orders} pair at $\varepsilon=0.25$, where
    federated (central DP) reduces median RQE by approximately
    $40\%$ relative to federated (local DP).}
    % \vspace{-1.25\baselineskip}
    \label{fig:instacart_2fk}
\end{figure*}
\subsection{Evaluating Synthetic Data Utility For Machine Learning Tasks}
\label{subsec:results_tstr}

To assess the utility of the synthetic data generated by our protocol for downstream machine learning tasks, we evaluate whether models trained on synthetic California data can predict employment status for individuals aged 16 and older. We train a class-weighted gradient boosting classifier \cite{GBM} on each synthetic release using individual attributes and evaluate all classifiers on the same held-out set of real data. As shown in Figure~\ref{fig:macro_auprc}, macro AUPRC declines for all three private methods as the privacy budget tightens. At \(\varepsilon=5\), the classifier trained on our federated (central DP) synthetic data achieves a macro AUPRC within one percentage point of centralized PrivPetal \citep{PrivPetal} and 2.5 percentage points below the real-data (TRTR) baseline. The per-class results in Figure~\ref{fig:auprc_by_clss} show that all methods achieve their lowest AUPRC for the minority unemployed class across all three privacy budgets. Even the TRTR baseline achieves only 12\% AUPRC for unemployment. At $\varepsilon=5$, the gap to the non-DP federated baseline is also largest for this class: unemployment AUPRC is about 2 percentage points lower for federated (central DP) and 3 percentage points lower for federated (local DP). Both private methods remain closer to the non-DP baseline for the majority classes: the employed and not-in-labor-force categories.

\subsection{Extending Federated Data Synthesis Beyond 2-Relation Databases}
\label{subsec:multi_fk_results}

So far, our experiments have used databases with a parent relation (primary) and a child relation (secondary). However, a database can contain a sequence of foreign-key references in which the same relation serves as both a parent and a child. To assess how well federated synthesis preserves utility in such a chain, we use Instacart (3R), where \texttt{orders} reference \texttt{users} and \texttt{order\_products} reference \texttt{orders}. We retain PrivPetal’s assumption that foreign-key relationships form a directed acyclic graph (DAG). This permits sequential synthesis in which referenced tables are generated before the tables that reference them. In Figure~\ref{fig:instacart_2fk}, we evaluate the synthetic
\texttt{user}--\texttt{order} and \texttt{order}--\texttt{order\_products}
pairs separately. We use a distinct query workload for each pair to compute RQE and report structural fidelity error for each pair. Both federated approaches produce linked synthetic data at both levels from records distributed across clients. On both the parent-child pairs, the federated (central DP) achieves lower RQE and structural fidelity error than the federated (local DP), while centralized PrivPetal \citep{PrivPetal} achieves the
lowest errors.

\section{Limitations}
Our proposed framework adapts PrivPetal \citep{PrivPetal} to the federated setting and inherits some of its limitations. In particular, modeled attributes must have discrete domains; continuous attributes therefore require additional discretization before synthesis. Another inherited limitation from PrivPetal is the inability to work with composite primary keys. 
We relax PrivPetal’s requirement that each parent record have at least one associated child by explicitly modeling zero-child groups (see Appendix~\ref{appendix:zero_child_parent}). For example, retaining AirBnB users with no recorded activity allows their account attributes to contribute to estimates of correlations within the \texttt{users} relation.

\section{Conclusion}

In this paper, we proposed Federated PrivPetal, a differentially private data synthesis framework for multi-relational data in federated settings. The framework learns relationships within and across tables from client summaries while keeping source records local. On the California census data, both variants achieved a median relative query error at most twice that of centralized PrivPetal \cite{PrivPetal} at every privacy budget tested. Both variants divide a fixed privacy budget among the measurements used to select dependencies and fit the model. As more measurements share that budget, less is available for each, increasing the noise needed for a given measurement. High-dimensional marginals are especially sensitive to this trade-off because many cells contain few records, so even modest noise can obscure dependencies. In the federated (central DP) variant, the server adds noise once per aggregate statistics. In the federated (local DP) variant, each client adds noise independently, so the noise variances add when the server aggregates the client statistics. This can reduce query accuracy relative to the central DP variant at the same privacy budget. In future work, we plan to investigate whether allocating the budget adaptively across measurements can improve utility, using a privacy filter to keep cumulative privacy loss within the overall budget.

\appendix

\counterwithin*{figure}{part}
\stepcounter{part}
\renewcommand{\thefigure}{A\arabic{figure}}
\setcounter{figure}{0}
\counterwithin*{table}{part}
\stepcounter{part}
\renewcommand{\thetable}{A\arabic{table}}
\setcounter{table}{0}
\renewcommand{\thesubsection}{A.\arabic{subsection}} 

\section*{Acknowledgements}

This research was conducted as part of Nokia's Veturi programme. The programme is supported by funding from Business Finland, whose contribution is gratefully acknowledged. 

\begin{ethics}

We used the publicly available California, Instacart, and AirBnB datasets solely to evaluate our data synthesis methods. We did not recruit participants or collect new personal data. In Section~\ref{subsec:results_tstr}, we used employment status prediction solely to evaluate the utility of the synthetic data for downstream machine learning tasks.
We therefore consider the additional risk to individuals represented in these datasets to be low.
We did not submit this study to an external ethics review panel.

\end{ethics}

\begin{openscience}

\begin{itemize}[leftmargin=2em, nosep]
    \item We describe the datasets used in our experiments and document how each was curated and preprocessed in Section~\ref{sec:experimental_setup}.
    \item We provide detailed pseudocode for the implementing our algorithm in Algorithm~\ref{alg:1} and Appendix~\ref{appendix:fedprivpetal_implementation}.
    \item We have provide open access to code used in our experiments. It is available at: 
\url{https://github.com/Nokia-Bell-Labs/dp_fed_synthetic_tabular_data}. It includes,
    \begin{itemize}[leftmargin=2em, nosep]
        \item instructions to preprocess the AirBnB and Instacart datasets,
        \item code to generate client partitions with skewed sizes or attribute-biased distributions, 
        \item scripts to run the proposed algorithm and the original PrivPetal baseline, and
        \item notebooks to post-process the synthetic data and evaluate their fidelity.
    \end{itemize}
\end{itemize}

\end{openscience}

\begin{ai}

The authors acknowledge using generative AI tools (OpenAI’s ChatGPT) to revise the draft in order to improve flow, and correct any typos, grammatical errors, and awkward phrasing. We also use generative AI tools to search for additional related work. All suggested references were checked against the original source. The research ideas, experimental design, and scientific claims of the paper were developed and written by the authors. LLMs were used only as supporting tools rather than to generate the core scientific contribution. We have manually verified and are responsible for the accuracy,
originality, and integrity of the output of all AI-based tools. 

\end{ai}

\bibliographystyle{plainnat}
\bibliography{bibliography}

\section{Appendix}

\subsection{Bias correction for the federated $\boldsymbol{R}$-score}
\label{appendix:unbias_r_score}

For a fixed group size $s$, let $n_s$ be the number of groups with
exactly $s$ child records. The server receives noisy marginals
$\widetilde{M}_{S,s}=M_{S,s}+Z_{S,s}$ for
$S\in\{\{A_i,A_j\},\{A_i\},\{A_j\}\}$ and a noisy group count
$\widetilde{n}_s=n_s+z_s$. Each cell of $Z_{S,s}$ has mean zero and
aggregate variance $\sigma^2_{S,s}$, and
$z_s\sim\mathcal{N}(0,\sigma^2_{n,s})$. The three marginal noise sources and the count noise are mutually independent. 

In non-DP setting, expanding
Equation~(\ref{eq:per_size_r_score}) gives
\begin{equation}
\label{eq:r_score_expanded}
\begin{aligned}
R_{ij,s}^2
&= \|M_{ij,s}\|_2^2
- \frac{2}{n_s}
  \langle M_{ij,s}, M_{i,s}\otimes M_{j,s}\rangle \\
&\quad + \frac{1}{n_s^2}
  \|M_{i,s}\|_2^2\|M_{j,s}\|_2^2.
\end{aligned}
\end{equation}

\paragraph{Corrections for the noisy marginals.}
For a marginal with $d_S$ cells,
\begin{align*}
\mathbb{E}\|\widetilde{M}_{S,s}\|_2^2
&= \|M_{S,s}\|_2^2
  + 2\langle M_{S,s},\mathbb{E}[Z_{S,s}]\rangle
  + \mathbb{E}\|Z_{S,s}\|_2^2 \\
&= \|M_{S,s}\|_2^2+d_S\sigma^2_{S,s}.
\end{align*}
Thus
\[
D_{S,s}=\|\widetilde{M}_{S,s}\|_2^2-d_S\sigma^2_{S,s}
\]
is unbiased for $\|M_{S,s}\|_2^2$. By independence of the one-way
marginal releases, $D_{i,s}D_{j,s}$ is unbiased for
$\|M_{i,s}\|_2^2\|M_{j,s}\|_2^2$. The inner product in
Equation~(\ref{eq:r_score_expanded}) is linear in each of its three marginal
arguments separately. Independence and zero-mean noise therefore give
\[
\mathbb{E}\!\left[
  \langle \widetilde{M}_{ij,s},
  \widetilde{M}_{i,s}\otimes\widetilde{M}_{j,s}\rangle
\right]
=
\langle M_{ij,s},M_{i,s}\otimes M_{j,s}\rangle.
\]

\paragraph{Taylor correction for the noisy group count.}
The reciprocal factors in Equation~(\ref{eq:r_score_expanded}) are
$f_1(n_s)=1/n_s$ and $f_2(n_s)=1/n_s^2$, where $f_k(x)=x^{-k}$ for
$k\in\{1,2\}$. The second-order Taylor expansion around $n_s$ is
\[
f_k(n_s+z_s)
=
f_k(n_s)+f_k'(n_s)z_s
+\frac{1}{2}f_k''(n_s)z_s^2+O(|z_s|^3).
\]
The linear term has mean zero, while the quadratic term contributes
$\tfrac{1}{2}\sigma^2_{n,s}f_k''(n_s)$ to the leading bias of the
plug-in reciprocal. Since $n_s$ is unknown, the server evaluates this
correction at $\widetilde{n}_s$.

The server includes group size $s$ in the score only if
$\widetilde{n}_s>\tau$, where $\tau>0$ is a public cutoff. For
$\widetilde{n}_s>\tau$, define
\[
q_{k,s}
=
f_k(\widetilde{n}_s)
-\frac{1}{2}\sigma^2_{n,s}f_k''(\widetilde{n}_s).
\]
Using $f_1''(x)=2x^{-3}$ and $f_2''(x)=6x^{-4}$ gives
\[
q_{1,s}
=
\frac{1}{\widetilde{n}_s}
-\frac{\sigma^2_{n,s}}{\widetilde{n}_s^3},
\qquad
q_{2,s}
=
\frac{1}{\widetilde{n}_s^2}
-\frac{3\sigma^2_{n,s}}{\widetilde{n}_s^4}.
\]
Set $q_{1,s}=q_{2,s}=0$ when $\widetilde{n}_s\le\tau$. With
$I_s=\mathbf{1}\{\widetilde{n}_s>\tau\}$, the corrected per-size
estimate is
\[
\begin{aligned}
\widehat{R_{ij,s}^2}
&= I_sD_{ij,s}
-2q_{1,s}
  \langle \widetilde{M}_{ij,s},
  \widetilde{M}_{i,s}\otimes\widetilde{M}_{j,s}\rangle \\
&\quad + q_{2,s}D_{i,s}D_{j,s}.
\end{aligned}
\]

\paragraph{Residual bias.}
Let
\[
\begin{aligned}
J_s &= \|M_{ij,s}\|_2^2, \\
C_s &= \langle M_{ij,s},M_{i,s}\otimes M_{j,s}\rangle, \\
P_s &= \|M_{i,s}\|_2^2\|M_{j,s}\|_2^2.
\end{aligned}
\]
Then $R_{ij,s}^2=J_s-2C_s/n_s+P_s/n_s^2$. The estimates of $J_s$,
$C_s$, and $P_s$ are unbiased and independent of the count-dependent
coefficients. Taking expectations and subtracting the target gives
\begin{equation}
\label{eq:bias_correction_eval}
\begin{aligned}
\mathbb{E}[\widehat{R_{ij,s}^2}]-R_{ij,s}^2
&= -\Pr(\widetilde{n}_s\le\tau)J_s
-2\left(\mathbb{E}[q_{1,s}]-\frac{1}{n_s}\right)C_s \\
&\quad +\left(\mathbb{E}[q_{2,s}]-\frac{1}{n_s^2}\right)P_s.
\end{aligned}
\end{equation}

Fix $n_s>\tau$ and choose $0<\delta<n_s-\tau$. On $|z_s|\le\delta$,
the cutoff is inactive and
$f_k''(\widetilde{n}_s)=f_k''(n_s)+O(|z_s|)$. Substitution into the
definition of $q_{k,s}$ gives
\begin{equation}
\label{eq:q_taylor_expansion}
\begin{aligned}
q_{k,s}
&= f_k(n_s)+f_k'(n_s)z_s
+\frac{1}{2}f_k''(n_s)(z_s^2-\sigma^2_{n,s}) \\
&\quad +O(|z_s|^3+\sigma^2_{n,s}|z_s|).
\end{aligned}
\end{equation}
The linear and centered quadratic terms have zero expectation under
the full Gaussian law. Restricting their expectations to
$|z_s|\le\delta$ introduces an exponentially small error as
$\sigma_{n,s}\to0$. The cutoff bounds both corrected reciprocals on
the complementary event, so that event also contributes an
exponentially small error. Since
\[
\mathbb{E}|z_s|^3+\sigma^2_{n,s}\mathbb{E}|z_s|
=O(\sigma_{n,s}^3),
\]
we obtain
\[
\mathbb{E}[q_{1,s}]=\frac{1}{n_s}+O(\sigma_{n,s}^3),
\qquad
\mathbb{E}[q_{2,s}]=\frac{1}{n_s^2}+O(\sigma_{n,s}^3).
\]
For fixed $n_s>\tau$, the probability of skipping group size $s$ is
also exponentially small. Substitution into
Equation~(\ref{eq:bias_correction_eval}) yields
\[
\mathbb{E}[\widehat{R_{ij,s}^2}]-R_{ij,s}^2
=O(\sigma_{n,s}^3).
\]
Thus the Taylor correction removes the bias of order
$\sigma^2_{n,s}$ in the per-size estimate before clipping.

\subsection{Bias correction for federated $\boldsymbol{h}$-Score}
\label{appendix:bias_corr_h_score}

For an unreleased candidate, the server obtains a fresh projected noisy
marginal $\widetilde{M^{\mathbb{P}}}_{S,s}=M_{S,s}\mathbb{P}_S+Z_{S,s}$, where $\mathbb{P}_S$
projects onto $r_S$ coordinates and
$Z_{S,s}\sim\mathcal{N}(0,\sigma^2_{S,s}I_{r_S})$. The server projects
the MRF prediction $\nu_{S,s}$ with the same $\mathbb{P}_S$. Conditional on the projection
and the information used to fit the current MRF before this release,
the projected residual $(M_{S,s}-\nu_{S,s})\mathbb{P}_S$ is fixed and the fresh
noise has mean zero. Expanding the squared norm gives
\[
\begin{aligned}
\mathbb{E}\!\left[
  \|\widetilde{M^{\mathbb{P}}}_{S,s}-\nu_{S,s}\mathbb{P}_S\|_2^2
\right]
&=
\|(M_{S,s}-\nu_{S,s})\mathbb{P}_S\|_2^2
+\mathbb{E}\|Z_{S,s}\|_2^2\\
&=
\|(M_{S,s}-\nu_{S,s})\mathbb{P}_S\|_2^2
+r_S\sigma^2_{S,s},
\end{aligned}
\]
where the cross term vanishes by the zero-mean property. Thus,
\[
\widehat{h}^{2}(S)
=
\sum_s
\left(
\|\widetilde{M^{\mathbb{P}}}_{S,s}-\nu_{S,s}\mathbb{P}_S\|_2^2
-r_S\sigma^2_{S,s}
\right)
\]
is conditionally unbiased for the sum of projected squared
$L_2$ discrepancies. If $\mathbb{P}_S$ has independent Gaussian entries of variance $1/r_S$ and is drawn independently of the residuals, averaging over the projection also gives
$\mathbb{E}[\widehat{h}^{2}(S)]
=\sum_s\|M_{S,s}-\nu_{S,s}\|_2^2$.

The server ranks cached and unreleased candidates in separate stages.
It uses $\widehat{h}^{2}$ to select which unreleased candidates receive full-marginal measurements for refitting the MRF.

\subsection{Fidelity Towards Preserving Parent With No Child Records}
\label{appendix:zero_child_parent}

\begin{figure}[htbp]
    \centering
    \includegraphics[width=0.7\linewidth]{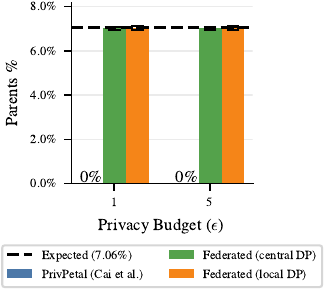}
    \caption{\textit{Fidelity towards synthesizing AirBnB users with no recorded sessions}: At $\varepsilon \in \{1,5\}$, both federated methods reproduce the observed share of users with no sessions (7.06\%) to within 0.1 percentage points. Centralized PrivPetal generates no such users because its algorithm does not accommodate zero-child parent records. Bars show average over five runs with $\pm 1$ standard error.}
    \vspace{-1.25\baselineskip}
    \label{fig:zero_child_plot}
\end{figure}

To evaluate how well our protocol preserves zero-child parents, we use the curated AirBnB dataset, with 7.06\% of users have no recorded sessions. As shown in Figure~\ref{fig:zero_child_plot}, at both $\varepsilon=1$ and $\varepsilon=5$, the proportion of synthetic users with no sessions is within 0.1 percentage points of the observed proportion under both federated (central DP) and federated (local DP). For context, PrivPetal \citep{PrivPetal} can only be trained on a sanitized version of AirBnB database, which excludes users with no sessions, and generated none at either privacy budget.

\subsection{Additional Figures}
\label{appendix:additional_figs}

\begin{figure*}
    \centering
    \includegraphics[width=\linewidth]{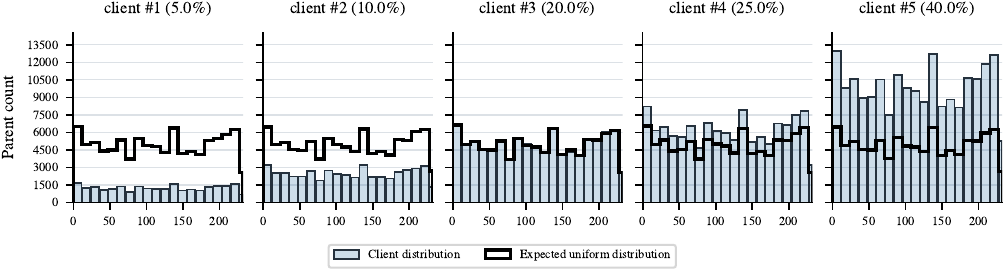}
    \caption{\textit{Client distributions under the \underline{skewed} partition}: In this configuration, California households are assigned randomly to $K=5$ clients whose shares range from $5\%$ to $40\%$. We group consecutive codes of the PUMA attribute into bins to make the histograms easier to read. The histograms show each client's household counts by PUMA bin alongside the counts expected under the uniform partition.}
    \label{fig:skewed_dist}
\end{figure*}

\begin{figure*}
    \centering
    \includegraphics[width=\linewidth]{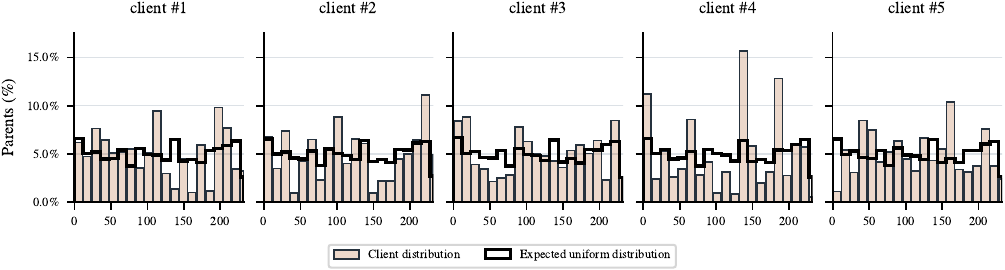}
    \caption{\textit{Client distributions under the \underline{attribute-biased} partition}: In this configuration, California households are assigned to clients based on the value of their PUMA attribute. We group consecutive PUMA codes into bins to make the histograms easier to read. The histograms depict the proportion of each client's households in each PUMA bin alongside the expected proportion under the uniform partition. Some PUMA bins are overrepresented on particular clients.}
    \label{fig:attribute_skew_dist}
\end{figure*}

\begin{figure*}
    \centering
    \includegraphics[width=\linewidth]{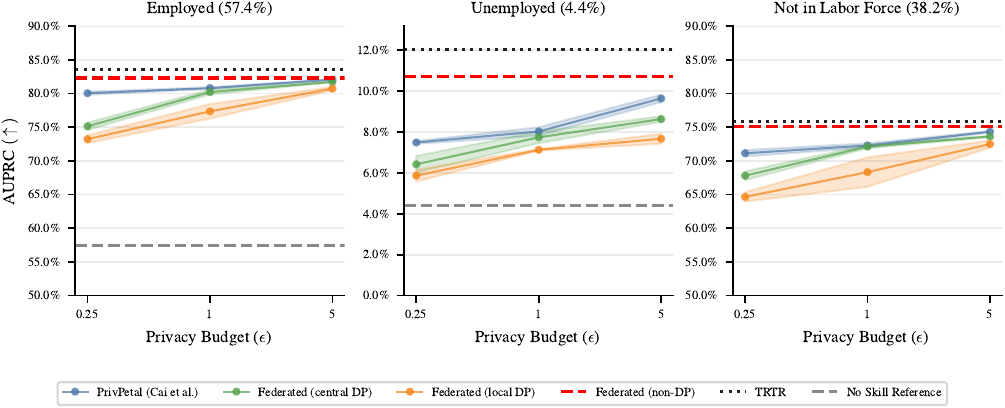}
    \caption{\textit{Per-class performance on the downstream employment classification task}: We report per-class AUPRC on held-out real data for classifiers trained on synthetic data. Points show average over five runs, with shaded region indicating $\pm 1$ standard error. The no-skill reference is the prevalence of each class in the held-out data. Unemployment is the most difficult class to predict at every privacy budget, with even the TRTR AUPRC of 12\%. At $\varepsilon=5$, the unemployment AUPRC for federated (central DP) and federated (local DP) is about 2 and 3 percentage points below the non-DP federated baseline, respectively.}
    \label{fig:auprc_by_clss}
\end{figure*}

In this section, we complement the results in Section~\ref{sec:results} with additional figures from the experiments. Figures~\ref{fig:skewed_dist} and~\ref{fig:attribute_skew_dist} illustrate how the skewed and attribute-biased partitions distribute households across clients. For the employment classification task, Figure~\ref{fig:auprc_by_clss} complements the macro AUPRC reported in Figure~\ref{fig:macro_auprc} by showing how performance varies across employment classes at each privacy budget.

\subsection{Supplementary Experimental Details}
\label{appendix:exp_suppliment}

In this section, we describe the datasets and privacy settings used in our experiments. Table~\ref{tab:datasets} lists each relation, its record and attribute counts, its role, and its foreign-key references. Table~\ref{tab:privacy-budgets} reports the target $\delta$ for each dataset and the share of the total $\mu^2$ budget allocated to each measurement family.

\begin{table*}[htbp]
    \centering
    \caption{Description of datasets used in the experiments}
    \label{tab:datasets}
    \small
    \setlength{\tabcolsep}{3pt}
    \begin{tabular}{@{}llccllccc@{}}
        \toprule
        \multicolumn{6}{c}{} &
        \multicolumn{3}{c}{\textbf{Children per parent}} \\
        \cmidrule(l){7-9}
        \textbf{Dataset} &
        \textbf{Relation} &
        \textbf{Records} &
        \textbf{Attributes} &
        \textbf{Role} &
        \textbf{References} &
        \textbf{Median} &
        \textbf{Max} &
        \textbf{Distinct} \\
        \midrule
        \multirow{2}{*}{California \citep{California}}
        & \texttt{households} & 616,115 & 10 & Primary
        & -- & -- & -- & -- \\
        & \texttt{individuals} & 1,690,642 & 15 & Secondary
        & \texttt{households} & 2 & 25 & 25 \\
        \midrule
        \multirow{2}{*}{Instacart (2R) \citep{Instacart}}
        & \texttt{orders} & 250,000 & 5 & Primary
        & -- & -- & -- & -- \\
        & \texttt{order\_products} & 2,523,930 & 3 & Secondary
        & \texttt{orders} & 8 & 99 & 86 \\
        \midrule
        \multirow{2}{*}{AirBnB \citep{Airbnb}}
        & \texttt{users} & 26,325 & 12 & Primary
        & -- & -- & -- & -- \\
        & \texttt{sessions} & 255,003 & 5 & Secondary
        & \texttt{users} & 9 & 20 & 20 \\
        \midrule
        \multirow{3}{*}{Instacart (3R) \citep{Instacart}}
        & \texttt{users} & 25,000 & 0 & Primary
        & -- & -- & -- & -- \\
        & \texttt{orders} & 75,000 & 5 & Secondary
        & \texttt{users} & 3 & 3 & 1 \\
        & \texttt{order\_products} & 616,560 & 3 & Secondary
        & \texttt{orders} & 8 & 13 & 13 \\
        \bottomrule
    \end{tabular}
\end{table*}
\begin{table*}[htbp]
  \centering
  \caption{Privacy budget allocation by measurement family and target $\delta$. Family allocations are proportion of the total $\mu^2$ budget. Actual utilization can be lower if fewer measurements are released than budgeted.}
  \label{tab:privacy-budgets}
  \small
  \begin{tabular}{@{}lcccc@{}}
    \toprule
    \textbf{Measurement family} & \textbf{California}
      & \textbf{Instacart (2R)} & \textbf{Instacart (3R)}$^{\ast}$ & \textbf{Airbnb} \\
    \midrule
    Group-size histogram                    & 0.10 & 0.10 & 0.10 & 0.10 \\
    Dependency estimation ($R$-scores)      & 0.25 & 0.25 & 0.25 & 0.25 \\
    Initial NPM measurements                & 0.55 & 0.60 & 0.60 & 0.60 \\
    MRF error estimation ($h$-scores)                   & 0.05 & 0.025 & 0.025 & 0.025 \\
    MRF Refinement Phase       & 0.05 & 0.025 & 0.025 & 0.025 \\
    \midrule
    Target $\delta$                         & $10^{-7}$ & $10^{-7}$ & $10^{-7}$ & $10^{-6}$ \\
    \bottomrule
  \end{tabular}
  \par\smallskip
  {\footnotesize 
  $^\ast$Instacart 3R splits its $\mu^2$ budget equally between $\texttt{users} \to \texttt{orders} \to \texttt{order\_products}$.}
\end{table*}

\subsection{Implementation of Federated PrivPetal Algorithm}
\label{appendix:fedprivpetal_implementation}

In this section, we provide the pseudocode that specifies how the synthetic relations $(\parent_{\mathrm{syn}},\child_{\mathrm{syn}})$ are generated using the Federated PrivPetal algorithm (Section~\ref{sec:fed_priv_petal}). Algorithm~\ref{alg:1} samples each parent together with its number of children, then generates those children one attribute at a time. For these draws it calls Algorithm~\ref{alg:2}, which fits and
refines a Markov random field (MRF) to aggregated noisy measurements. The steps that are executed at the clients' end or may require fresh measurements from them are highlighted in \textcolor{red}{red}.
We describe the steps in the algorithms in more detail below.

\begin{itemize}[leftmargin=1em,nosep,itemsep=1pt]
\item \textbf{Measuring group size.} After clipping negative counts to zero, we round each bin down. We then add one to the bins with the largest fractional parts until their sum equals the rounded total.

\item \textbf{Measuring group contributions.} Clients compute normalized permutation marginals (NPMs) locally. In a group of size $s$, each ordered selection of $k$ distinct children receives weight $1/P(s,k)$. Each eligible group therefore contributes total weight one (Section~\ref{sec:npms}).

\item \textbf{Selecting Useful Attributes.} To select useful attributes for a target $A_i$, we consider each family of
marginals described in Section~\ref{sec:npms}. Within a family, each candidate scope
$S$ contains $A_i$ and the attributes we propose to model with it.
We compute the pair score $\widehat{R^2_{ij}}$ by combining the corrected
per-size scores from Appendix~\ref{appendix:unbias_r_score} using Equation~(\ref{eq:r-score}). Among the eligible scopes
containing $A_i$, we select the one that maximizes correlation-based feature selection (CFS) \cite{CFS}
\[
\frac{\sum_{A_j\in S\setminus\{A_i\}}\widehat{R^2_{ij}}}
{\sqrt{|S|+\sum_{\substack{A_j,A_\ell\in S\setminus\{A_i\}\\j\ne\ell}}
\widehat{R^2_{j\ell}}}}.
\]
The numerator rewards attributes that are strongly associated with $A_i$.
The denominator penalizes larger scopes and scopes in which the other
attributes are strongly associated with one another. If a family contains
no eligible scope for $A_i$, we skip it for that target.

\item \textbf{Adding DP noise. } In local DP, clients add noise before sending their measurements. In central DP, the trusted server adds noise after aggregating the client-wise measurements as described in (Figure~\ref{fig:comms_diagram}(b)).

\item \textbf{Reuse of measurements.} The server caches each released NPM. If a cached marginal includes all the requested attributes, the server can derive the requested marginal by doing a summation over the additional attributes for each group size covered by the release. For example, suppose the server holds a cached noisy NPM on attributes $A_i,A_j,A_\ell$ from a previous release and needs the NPM on $A_i,A_j$.
For each group size $s$ and each pair of values $(a_i,a_j)$, it computes
\[
  \widetilde M_{\{A_i,A_j\},s}(a_i,a_j)
  \gets
  \sum_{a_\ell}
  \widetilde M_{\{A_i,A_j,A_\ell\},s}(a_i,a_j,a_\ell).
\]

\item \textbf{MRF fitting.} For each selected scope $S$, the server adjusts the noisy counts so they are nonnegative and sum to the corresponding noisy total. When that total is positive, the server divides each adjusted count by it to obtain $\hat p_S$. It then fits the MRF by minimizing
the loss in Section~\ref{sec:mrfs}, which measures how closely the model's marginals
match these estimates.

\item \textbf{Model refinement.} For a cached marginal, Equation~(\ref{eq:h_score_cached}) compares its noisy counts with the model's expected counts $\nu_{S,s}=\bar n_s p_{S,s}$. For uncached marginals, Equation~(\ref{eq:h_score_noncached}) scores a fresh noisy projection against the projected expected counts. The server requests full marginals for the highest-scoring candidates within the release limits of Section~6, then refits the model. Then, the server requests full marginals for the highest-scoring new  within the release limits of Section~\ref{sec:privacy_analysis}, then refits the model.
\end{itemize}

\begin{algorithm}
\small\raggedright
\caption{\textsc{LearnMRF}$(V,s_{\min})$}
\label{alg:2}
\begin{algorithmic}[1]
\Require Attributes $V$, minimum group size $s_{\min}$, cache, round limits $R_c,R_n$,
release reserves $B_{\rm proj},B_{\rm full}$, usefulness threshold $\lambda$
\State $\mathcal Q\gets\Call{EligibleScopes}{V,s_{\min}}$
\State $\mathcal S\gets\{\{s\}\}$
\For{$A_i\in V$ with an eligible cached scope}
  \State $S\gets\Call{SelectBestScope}{A_i,\text{cached }\mathcal Q}$
  \State $\mathcal S\gets\mathcal S\cup\{S\}$
\EndFor
\State $p_\theta\gets\Call{Fit}{\mathcal S,s_{\min}}$
\State $C\gets\{S\in\mathcal Q\setminus\mathcal S\mid S\text{ is cached}\}$
\State $F\gets\{S\in\mathcal Q\setminus\mathcal S\mid S\text{ is uncached and }
  \lambda\text{-useful}\}$
\While{\shortstack[l]{$(R_c>0\land C\ne\varnothing)\lor$\\
  $(\min(R_n,B_{\rm proj},B_{\rm full})>0\land F\ne\varnothing)$}}
  \If{$R_c>0\land C\ne\varnothing$}
    \State $\mathcal S\gets\mathcal S\cup\Call{Top}{C,h_{\rm cached}}$
    \State $C\gets C\setminus\mathcal S$
    \State $R_c\gets R_c-1$
  \Else
    \State $B\gets\Call{SampleBatch}{F,B_{\rm proj}}$
    \For{$S\in B$}
      \State \textcolor{red}{$(\widetilde{M^{\mathbf P}_{S,s}})_s
        \gets\Call{DPEstimates}{(M_{S,s}\mathbf P_S)_s}$}
      \State $B_{\rm proj}\gets B_{\rm proj}-1$
    \EndFor
    \State $T\gets\Call{Top}{B,\widehat h^2_{\rm new},B_{\rm full}}$
    \For{$S\in T$}
      \State \textcolor{red}{$\Call{Acquire}{S}$}
      \State $B_{\rm full}\gets B_{\rm full}-1$ if a full release was made
      \State $\mathcal S\gets\mathcal S\cup\{S\}$
    \EndFor
    \State $F\gets\{S\in F\mid S\text{ is still uncached}\}$
    \State $R_n\gets R_n-1$
  \EndIf
  \State $p_\theta\gets\Call{Fit}{\mathcal S,s_{\min}}$
\EndWhile
\State \Return $p_\theta$
\end{algorithmic}
\end{algorithm}

\begin{algorithm}
\small\raggedright
\caption{\textsc{DPEstimates}$(q)$}
\label{alg:3}
\begin{algorithmic}[1]
\Require Query $q$ in family $f$, DP setting, $(\varepsilon,\delta)$,
family allocation $w_f$, release cap $B_f$, shared counter $N_f$
with $w_f>0$ and $N_f<B_f$
\State $\mu_\star\gets$ Solving Equation~(\ref{eq:fedprivpetal-gdp})
\State $\mu_f\gets\mu_\star\sqrt{w_f/B_f}$
\State $\sigma_q\gets\Delta_q/\mu_f$
\For{\textcolor{red}{each client $c$}}
  \State \textcolor{red}{Evaluate $q(\mathcal D_c)$ locally}
  \If{\textcolor{red}{local DP}}
    \State \textcolor{red}{Draw $Z_{c,q}\sim\mathcal N(0,\sigma_q^2 I)$}
    \State \textcolor{red}{Send $q(\mathcal D_c)+Z_{c,q}$ to server}
  \Else
    \State \textcolor{red} {Send $q(\mathcal D_c)$ to trusted server}
  \EndIf
\EndFor
\If{local DP}
  \State $\tilde q\gets\sum_c [q(\mathcal D_c)+Z_{c,q}]$
\Else
  \State $Z_q\sim\mathcal N(0,\sigma_q^2 I)$ \Comment{trusted server}
  \State $\tilde q\gets\sum_c q(\mathcal D_c)+Z_q$
\EndIf
\State $N_f\gets N_f+1$
\State \Return $\tilde q$
\end{algorithmic}
\end{algorithm}

\FloatBarrier
\end{document}